\pdfoutput=1
\documentclass[aps,pra,twocolumn,superscriptaddress,amsmath,amssymb,floatfix]{revtex4-1}

\usepackage[utf8]{inputenc}
\usepackage[T1]{fontenc}
\usepackage{graphicx}
\usepackage{bm}
\usepackage{xcolor}
\usepackage[normalem]{ulem}
\usepackage{amsthm}
\usepackage[colorlinks=true,allcolors=black]{hyperref}

\newtheorem{theorem}{Theorem}
\newtheorem{proposition}{Proposition}
\newtheorem{lemma}{Lemma}
\newtheorem{corollary}{Corollary}
\newtheorem{remark}{Remark}

\newcommand{\Tr}{\operatorname{Tr}}
\newcommand{\tr}{\operatorname{tr}}
\newcommand{\Id}{\mathbb{I}}
\newcommand{\M}{\mathcal{M}}
\newcommand{\Cat}{\mathrm{Cat}}
\newcommand{\Wg}{\mathrm{Wg}}
\newcommand{\Der}{\mathrm{Der}}
\newcommand{\sgn}{\operatorname{sgn}}
\newcommand{\Var}{\operatorname{Var}}
\newcommand{\dd}{\mathrm{d}}
\newcommand{\OP}{\mathrm{O}_{\mathrm{P}}}
\newcommand{\oP}{\mathrm{o}_{\mathrm{P}}}
\newcommand{\ppr}{\widehat W}

\begin{document}

\title{Non-unitality of random quantum channels: \\
semicircle law and finite-size corrections}

\author{\L{}ukasz Pawela}
\affiliation{Institute of Theoretical and Applied Informatics, Polish Academy of Sciences, Ba\l{}tycka 5, 44-100 Gliwice, Poland}
\author{Zbigniew Pucha\l{}a}
\affiliation{Institute of Theoretical and Applied Informatics, Polish Academy of Sciences, Ba\l{}tycka 5, 44-100 Gliwice, Poland}
\author{Karol \.{Z}yczkowski}
\affiliation{Institute of Theoretical Physics, Jagiellonian University, \L{}ojasiewicza 11, 30-348 Krak\'ow, Poland}
\affiliation{Center for Theoretical Physics, Polish Academy of Sciences, Al.~Lotnik\'ow 32/46, 02-668 Warsaw, Poland}

\date{December 23, 2026}

\begin{abstract}
We study how far generic quantum operations preserve the maximally mixed state. To this end we introduce the non-unitality shift for maps between state spaces of dimensions $d_1$ and $d_2$. Random operations are generated from Stinespring isometries distributed according to the Haar measure, with an environment of dimension $M$. The choice $M=d_1d_2$ gives the uniform (Hilbert--Schmidt) measure on the set of quantum channels. For this measure, when $d_1$ and $d_2$ are both large, whatever their ratio, the limiting empirical spectral distribution is the Wigner semicircle law. For a fixed input dimension and $d_2\to\infty$ the limiting distribution is a shifted Marchenko--Pastur law, while  the largest eigenvalue displays
 Tracy--Widom fluctuations of the unitary class.
For fixed dimensions $d_1$ and $d_2$ the finite-size corrections to the moments of the spectral density, are given explicitly in terms of binomial coefficients, Catalan numbers and Harer--Zagier numbers.
We also study the classical stochastic matrices obtained by superdecoherence of random quantum channels. The components of their deviation from bistochasticity are asymptotically Gaussian, and their typical size is smaller, by a factor asymptotically equal to $\sqrt{d_1d_2}$, than that of random stochastic matrices drawn from the uniform measure.
\end{abstract}

\maketitle

\section{Introduction}

Random matrix ensembles are commonly used to describe the properties of generic quantum systems. For an open quantum system the object of study is often a quantum operation rather than a Hamiltonian or a unitary evolution operator. Random quantum channels provide a useful model of the noise acting on a system, and they find many applications in quantum information theory \cite{1,2}.

An ensemble of random quantum operations whose input and output states have the same dimension was introduced \cite{3}. The corresponding uniform measure is determined by the Hilbert--Schmidt distance between the Choi matrices of these maps. For arbitrary input and output dimensions it was shown \cite{4} that three methods of constructing random channels, based on their Choi matrices, their Kraus operators and their Stinespring isometries, lead to the same family of probability measures, of which the uniform measure is a special case. Spectral and entanglement properties of channels generated by random isometries were studied in connection with additivity problems \cite{5,6}. Moments of random quantum marginals were computed with Weingarten calculus \cite{46}. This ensemble has also been used to compare two unknown channels in a single use \cite{7}. Distances between generic channels, and between a random channel and the completely depolarizing channel, were analysed \cite{8} for the uniform measure. Note that the almost randomizing maps studied \cite{9}, constructed as random unitary channels with few Kraus operators, preserve the maximally mixed state.

This work aims to determine how far a generic operation $\Phi:\M_{d_1}(\mathbb{C})\to\M_{d_2}(\mathbb{C})$ preserves the maximally mixed state. To characterize this property it is convenient to consider the difference between the image under $\Phi$ of the state $\Id_{d_1}/d_1$ and the state $\Id_{d_2}/d_2$,
\begin{equation}
  S := \Phi(\Id_{d_1}/d_1)-\Id_{d_2}/d_2 ,
  \label{eq:S}
\end{equation}
which we call the non-unitality shift. The $d_2\times d_2$ matrix $S$ is Hermitian and traceless. For $d_1=d_2$, $S=0$ if and only if the channel $\Phi$ is unital. When the channel maps states of different dimensions, trace preservation rules out $\Phi(\Id_{d_1})=\Id_{d_2}$. The condition $S=0$ then means that the maximally mixed state is sent to the maximally mixed state.
 In both cases the spectrum of $S$ characterizes the departure from this property.

 The degree of non-unitality of a channel plays an important role in various applications in quantum information theory. Contractivity of the Hilbert–Schmidt norm $L_2$ and of other $L_p$ norms with $p>1$ holds if and only if the map is unital \cite{PGWPR06}. Hence, non-unitality determines to what extent the Hilbert–Schmidt distance violates monotonicity. In quantum teleportation, noise usually degrades the entanglement of a bipartite state, which can be measured by the fully entangled fraction, i.e. the fidelity $F$ with respect to the closest maximally entangled state. A two-qubit state $\rho$ is useful for standard quantum teleportation if $F> 1/2$. Local unital operations cannot enhance $F$ \cite{LL25}, which motivates the study of non-unital channels. Recent studies \cite{SS23} emphasized the role of non-unitality in improving the performance of a quantum channel.

 In this work we investigate ensembles of random channels \cite{3}
 and study their non-unitality.
 It was established \cite{4}  that, for $1\ll d_1\ll d_2$, the empirical spectral distribution of the rescaled shift converges to the semicircle law. Here we study other relations between $d_1$ and $d_2$, and the effects of finite dimensions. To this end we represent the rescaled shift as the conditional expectation of a centred Wishart matrix, given the random isometry that generates the map. Recall that when the number of samples grows faster than the dimension of the matrix, the spectral density of a properly centred and rescaled real Wishart matrix tends to the semicircle law \cite{10}, and its largest eigenvalue tends to the edge of the support \cite{11}. In the complex case considered here, the semicircle law for the mean density was obtained \cite{12}, where the almost sure convergence of the two extreme eigenvalues to $\pm 2$ is also stated. The extension of the result on the upper edge to the complex case was pointed out \cite{11}. The key idea of our approach is to control the difference between the rescaled shift and the centred Wishart matrix, for every ratio $d_1/d_2$. In \cite{4} the comparison holds only for $1\ll d_1\ll d_2$; here the exact identity below covers all ratios.

The main results of this work are the following. Under the conditions on the environment dimension stated in Theorem~\ref{thm:bulk}, we obtain the limiting density of the rescaled shift. In particular, for channels generated from the uniform measure, the semicircle law is recovered for large $d_1$ and $d_2$, while at fixed input dimension the density follows a shifted Marchenko--Pastur law. It is therefore natural to ask how this result is modified at finite dimensions. For the uniform ensemble we show that the two dominant corrections can be evaluated separately, and we obtain explicit expressions for their coefficients.

We then analyse the extreme eigenvalues. The rescaled operator norm tends to $2$ in probability when both dimensions tend to infinity, for every ratio between them. Refining the comparison with the Wishart matrix yields Tracy--Widom fluctuations at the upper edge for arbitrary $d_1$ as $d_2\to\infty$, and at both edges if $d_1\ge2$. The soft edges are asymptotically independent, yielding, for a fixed positive ratio $d_1/d_2$, a limiting distribution function of the rescaled operator norm equal to the square of the Tracy--Widom distribution function. Finally, we study the classical stochastic matrices obtained by superdecoherence. Their deviation from bistochasticity coincides with the diagonal of $S$. We obtain the exact variance of its components and their Gaussian limit.

The paper is organized as follows. In Sec.~\ref{sec:setup} we introduce the notation and derive some useful identities. The asymptotic spectral density is studied in Sec.~\ref{sec:bulk}, the extreme eigenvalues in Sec.~\ref{sec:edge}, and the classical stochastic matrices in Sec.~\ref{sec:classical}. The conclusions are given in Sec.~\ref{sec:conclusions}. Appendices~\ref{app:proofs}--\ref{app:methods} contain proofs, finite-size corrections and computational methods; Lemma~\ref{lem:Rop}, Theorems~\ref{thm:upper} and~\ref{thm:lower}, and Appendix~\ref{app:jointedges} establish the extended edge laws and their joint limit.

\section{Setup and exact identities}
\label{sec:setup}

Consider a random quantum operation represented by a Stinespring isometry $V:\mathbb{C}^{d_1}\to\mathbb{C}^{d_2}\otimes\mathbb{C}^{M}$, distributed according to the Haar measure, so that $\Phi(\rho)=[\mathrm{id}_{d_2}\otimes\Tr_M](V\rho V^\dagger)$. The triple $(d_1,d_2,M)$ is called \emph{admissible} if $M\in\mathbb{N}$ and $Md_2\ge d_1$. The choice $M=d_1d_2$ leads to the uniform (flat, Hilbert--Schmidt) measure \cite{4}. Introducing $A:=\Phi(\Id_{d_1}/d_1)$ we have $S=A-\Id_{d_2}/d_2$, and we define
\begin{equation}
  \begin{aligned}
    X&:=\sqrt{d_1d_2M}\,S,\qquad \tr:=\Tr/d_2,\\
    \mu_{2j}&:=\mathbb{E}\,\tr(X^{2j}),\qquad\mu_k:=\mathbb{E}\,\tr(X^{k}),\ k\ge0.
  \end{aligned}
  \label{eq:X}
\end{equation}
Let $\Cat_j=\frac{1}{j+1}\binom{2j}{j}$ denote the Catalan numbers. They are the even moments of the semicircle law $\dd\varrho_{\rm sc}(x)=\frac{1}{2\pi}\sqrt{4-x^2}\,\dd x$, supported on $[-2,2]$. To describe the spectrum of $X$ we use the empirical measure $\varrho(X):=d_2^{-1}\sum_{i=1}^{d_2}\delta_{\lambda_i(X)}$, and $\Rightarrow$ denotes the weak convergence of probability measures. For a matrix $B$, $\|B\|_1=\Tr|B|$ denotes the trace norm, $\|B\|_{\rm op}$ the largest singular value and $\|B\|_F$ the Frobenius norm; $\tr$ is the normalized trace.

\emph{Weingarten calculus.} Set $D:=d_2M$. To evaluate the moments of $A$ we use the following identity for the entries of a Haar isometry, with output indices $i\in[d_2]\times[M]$ and input indices $a\in[d_1]$:
\begin{equation}
  \mathbb{E}\prod_{p=1}^{k}V_{i_pa_p}\bar V_{i'_pa'_p}
  =\sum_{\sigma,\tau\in S_k}\Wg_D(\sigma\tau^{-1})\prod_{p=1}^{k}
   \delta_{i_p i'_{\sigma(p)}}\,\delta_{a_p a'_{\tau(p)}},
  \label{eq:wg}
\end{equation}
valid for $D\ge k$ \cite{5,13}. Expanding this expression and summing over the free output, environment and input indices, we obtain
\begin{equation}
  \mathbb{E}\,\Tr(A^k)=\frac{1}{d_1^{k}}\sum_{\sigma,\tau\in S_k}\Wg_D(\sigma\tau^{-1})\,
  M^{c(\sigma)}\,d_1^{\,c(\tau)}\,d_2^{\,c(\gamma\sigma)},
  \label{eq:EtrA}
\end{equation}
where $c(\cdot)$ denotes the number of cycles and $\gamma=(1\,2\,\cdots\,k)$. Equation~\eqref{eq:EtrA} can also be derived from Proposition~4.2 of Ref.~\cite{5}, applied to a projector of rank $d_1$ subject to a Haar rotation, distributed as $VV^\dagger$, for which the matrix $Y$ of that reference has the law of $d_1A$. Setting $k=2$ we obtain
\begin{equation}
  \mu_2=\frac{M(d_2^{2}-1)(Md_2-d_1)}{d_2\big((Md_2)^{2}-1\big)},
  \label{eq:mu2}
\end{equation}
which, for the uniform measure, reduces to $\mu_2=d_1^2(d_2^2-1)^2/(d_1^2d_2^4-1)$. This motivates the normalization \eqref{eq:X}. Equation~\eqref{eq:mu2} is the second-moment case of the exact covariance identity of %
 Eq.~(32) in Ref.~\cite{4};  see also
  Ref.~\cite{5}. The rational expressions are valid for $Md_2>1$. The only admissible triple with $Md_2=1$ is $(1,1,1)$, for which $X=0$ and $\mu_2=0$.

It is convenient to write Eq.~\eqref{eq:EtrA} in the basis of characters.
Let $\lambda$ be an integer partition of $k$, written $\lambda\vdash k$, let $\chi^\lambda$ be the corresponding irreducible character of $S_k$, $f^\lambda=\chi^\lambda(\mathrm{id})$, and let $\ell(\lambda)$ be the number of rows of $\lambda$. Let $C_\lambda(x)=\prod_{w\in\mathcal{C}(\lambda)}(x+w)$ be the product of the contents, where $\mathcal{C}(\lambda)$ is the multiset of contents (column index minus row index) of the boxes of $\lambda$. Using $\Wg_D(\pi)=\frac{1}{k!}\sum_\lambda f^\lambda\chi^\lambda(\pi)/C_\lambda(D)$ and the relation $\sum_\tau\chi^\lambda(\sigma\tau^{-1})d_1^{\,c(\tau)}=C_\lambda(d_1)\chi^\lambda(\sigma)$, we obtain
\begin{equation}
  \mathbb{E}\,\Tr(A^k)=\frac{1}{d_1^{k}\,k!}\sum_{\lambda\vdash k}
  f^\lambda\,\frac{C_\lambda(d_1)}{C_\lambda(d_2M)}\,J_\lambda,
  \label{eq:EtrA_char}
\end{equation}
\begin{equation}
  J_\lambda=\sum_{\sigma\in S_k}\chi^\lambda(\sigma)\,M^{c(\sigma)}\,d_2^{\,c(\gamma\sigma)}.
  \label{eq:J}
\end{equation}
Equations \eqref{eq:EtrA_char} and \eqref{eq:J} are exact for $d_2M\ge k$. Since $C_\lambda(d_1)=0$ when $\ell(\lambda)>d_1$, only partitions with at most $d_1$ rows contribute, while $C_\lambda(d_2M)\ne0$. The centred moments follow from
$\mathbb{E}\,\Tr(S^{2j})=\sum_{i=0}^{2j}\binom{2j}{i}(-1/d_2)^{2j-i}\,\mathbb{E}\,\Tr(A^i)$.

\emph{Separation of variables.} To relate $A$ to a Wishart matrix, consider a complex Ginibre matrix $W$ of size $(Md_2)\times d_1$ with $\mathbb{E}|W_{Ia}|^2=1$. Let $G_i$, $i=1,\dots,M$, be its blocks of size $d_2\times d_1$. Introduce $H:=W^\dagger W=\sum_i G_i^\dagger G_i$ and $V:=WH^{-1/2}$. Then
\begin{equation}
  d_1A=\Tr_M(VV^\dagger)=\sum_{i=1}^{M}G_i H^{-1}G_i^\dagger ,
  \label{eq:reduction}
\end{equation}
which is the partial trace of the projector onto a random Haar subspace of dimension $d_1$ in $\mathbb{C}^{d_2}\otimes\mathbb{C}^M$. For $d_1=1$ the construction gives an induced random state \cite{5,14,15}. For $d_1>1$ the normalization involves $H^{-1/2}$ rather than a scalar, so $A$ cannot be identified with a normalized Wishart matrix. However, if we reshape $W$ into a $d_2\times p$ matrix $\ppr$, with $p:=Md_1$, we obtain the usual complex Wishart matrix $\ppr\ppr^\dagger=\sum_i G_iG_i^\dagger$. Following Ref.~\cite{12}, we centre and renormalize it:
\begin{equation}
  Z:=\frac{\ppr\ppr^\dagger-p\,\Id}{\sqrt{d_2p}}
  =\frac{\ppr\ppr^\dagger}{d_1d_2}-d_1\Id\qquad(\text{uniform measure}),
  \label{eq:Z}
\end{equation}
and note that $\sqrt{d_2p}=\sqrt{d_1d_2M}$.

\begin{lemma}[Separation of variables]
\label{lem:decouple}
For every admissible triple $(d_1,d_2,M)$ the following holds: (i) $V$ and $H$ are independent, and $V$ is Haar distributed; (ii) $\mathbb{E}[Z\,|\,V]=X$. Consequently, with $R:=Z-X$,
\begin{equation}
  \mathbb{E}\,\tr(R^2)=1-\mu_2=\frac{Md_1(d_2^2-1)+d_2(M^2-1)}{d_2\big((Md_2)^2-1\big)},
  \label{eq:trR2}
\end{equation}
which, for the uniform measure, equals $(2d_1^2d_2^2-d_1^2-1)/(d_1^2d_2^4-1)\le 2/d_2^{2}$ for $(d_1,d_2)\ne(1,1)$. For $(d_1,d_2,M)=(1,1,1)$ we have $\mathbb{E}\,\tr(R^2)=1$, so the bound $\mathbb{E}\,\tr(R^2)\le 2/d_2^2$ holds for every pair of dimensions in the uniform ensemble.
\end{lemma}

\begin{proof}
(i) The relation $W=VH^{1/2}$ is the polar decomposition, and the invariance of $W$ under $W\mapsto UW$ implies that the conditional law of $V$ given $H$ is Haar.
(ii) Denote by $V_i$ the blocks of $V$. Then $G_i=V_iH^{1/2}$ and $\ppr\ppr^\dagger=\sum_iV_iHV_i^\dagger$. Since $\mathbb{E}H=Md_2\Id$ and $H$ is independent of $V$, we have $\mathbb{E}[\ppr\ppr^\dagger|V]=Md_2\Tr_M(VV^\dagger)=Md_2d_1A$, and hence $\mathbb{E}[Z|V]=\sqrt{d_2p}\,(A-\Id/d_2)=X$. Since $X$ is $V$-measurable, $\mathbb{E}\,\tr(R^2)=\mathbb{E}\,\tr(Z^2)-\mathbb{E}\,\tr(X^2)$, while Wick's calculus gives $\mathbb{E}\,\tr(Z^2)=1$. Equation \eqref{eq:mu2} then implies \eqref{eq:trR2}. The bound for the uniform measure is equivalent to $d_2^2(d_1^2+1)\ge2$. For $(1,1,1)$ we have $X=0$ and $Z=|W|^2-1$, where $|W|^2$ is exponentially distributed with mean one, so $\mathbb{E}\,\tr(R^2)=\Var|W|^2=1$.
\end{proof}

\emph{Moments of $Z$.} By the genus expansion of the moments of complex Wishart matrices \cite{16}, in the form given by Theorem~2.2 of Ref.~\cite{12}, for every $(d_2,p)$ and $k$ we have
\begin{equation}
  \mathbb{E}\,\tr(Z^{k})=\sum_{\omega\in S_k^{\,\circ}}d_2^{-2g(\omega)}\,\theta^{\,|\omega|-k/2},
  \qquad \theta:=\frac{d_2}{p}=\frac{d_2}{Md_1},
  \label{eq:wish}
\end{equation}
where $S_k^{\,\circ}$ denotes the set of fixed-point-free permutations of $[k]$, $|\omega|=k-c(\omega)$, and $g(\omega)=\tfrac12\big(|\omega|+|\omega^{-1}\gamma|-k+1\big)\ge0$ is the genus. All terms are nonnegative, and for the uniform measure $\theta=1/d_1^2$.

\begin{lemma}[Uniform bound on even moments]
\label{lem:unifmom}
For every admissible triple $(d_1,d_2,M)$ and $j\ge1$,
\begin{equation}
  0\le\mathbb{E}\,\tr(X^{2j})\le\mathbb{E}\,\tr(Z^{2j})\le\Der_{2j}\,\max(1,\theta)^{\,j-1},
  \label{eq:unifbound}
\end{equation}
where $\Der_{2j}=\#S_{2j}^{\,\circ}$ is the number of derangements. In particular, for the uniform measure $0\le\mu_{2j}\le\Der_{2j}$ for every pair $(d_1,d_2)$.
\end{lemma}

\begin{proof}
The map $Y\mapsto\tr(Y^{2j})$ is convex on Hermitian matrices, so the conditional Jensen inequality and Lemma~\ref{lem:decouple}(ii) give the middle inequality. In \eqref{eq:wish} each term is bounded by $\max(1,\theta)^{j-1}$, since $g\ge0$ and every fixed-point-free $\omega\in S_{2j}$ satisfies $0\le|\omega|-j\le j-1$.
\end{proof}

\begin{lemma}[Comparison of moments]
\label{lem:transfer}
If $\theta\le\Theta<\infty$, then for every $k\ge2$,
\begin{equation}
  \begin{aligned}
  &\Big|\mathbb{E}\,\tr(X^{k})-\mathbb{E}\,\tr(Z^{k})\Big|\\
  &\quad\le k\,\Der_{2k-2}^{1/2}\,\max(1,\Theta)^{\frac{k-2}{2}}\,\sqrt{1-\mu_2}\,.
  \end{aligned}
  \label{eq:transfer}
\end{equation}
\end{lemma}

The proof of this lemma, based on the Schatten--H\"older inequality for normalized traces, is given in Appendix~\ref{app:proofs}. Since $X$ and $Z$ are both of size $d_2$, the estimate contains no extra factor depending on the dimension. This is essential later on, since no condition on the ratio of the input and output dimensions is needed in the results below.

\section{Limiting spectral law}
\label{sec:bulk}

To study the asymptotic spectral density of $X$ it is convenient to introduce two parameters,
\begin{equation}
  q:=\frac{d_1}{Md_2},\qquad \theta=\frac{d_2}{Md_1},\qquad q\,\theta=\frac1{M^2}.
  \label{eq:qtheta}
\end{equation}
The identity
\begin{equation*}
  q+\frac{1}{d_2^{2}}-(1-\mu_2)
  =\frac{d_1d_2^{2}(M^{2}-1)+Md_2(d_2^{2}-1)}{M\,d_2^{3}\big((Md_2)^{2}-1\big)}
\end{equation*}
implies that $1-\mu_2\le q+d_2^{-2}$ for $Md_2>1$, while for $(1,1,1)$ we have $1-\mu_2=1<2=q+d_2^{-2}$. For $\theta\ge0$ let $\nu_\theta$ denote the probability measure with free cumulants
\begin{equation}
  \kappa_1=0,\qquad \kappa_b=\theta^{(b-2)/2}\quad(b\ge2).
  \label{eq:nu}
\end{equation}
For $\theta=0$ we get the semicircle law $\nu_0=\varrho_{\rm sc}$. For $\theta>0$ the measure $\nu_\theta$ describes the variable $(y-1)/\sqrt\theta$, where $y\sim\mathrm{MP}_\theta$ follows the Marchenko--Pastur law of ratio $\theta$ and unit mean. Its continuous part is supported on $[-2+\sqrt\theta,\,2+\sqrt\theta]$, and for $\theta>1$ there is an atom of mass $1-1/\theta$ at $-1/\sqrt\theta$.

Throughout the paper, almost sure statements refer to a sequence of channels, one for each value of the index $m$, defined on a common probability space with an arbitrary joint law. We call such a sequence \emph{summable} if $\sum_{m} d_2(m)^{-2}<\infty$. A \emph{ray} is a sequence $(d_1,d_2)=(a_1\ell,a_2\ell)$, $\ell=1,2,\dots$, for fixed positive integers $a_1$ and $a_2$. At fixed $d_1$ the index is $d_2$ itself, and the sequence $d_2=1,2,\dots$ is summable. We write $Y_n=\OP(a_n)$ if the sequence $Y_n/a_n$ is tight, and $Y_n=\oP(a_n)$ if $Y_n/a_n\to0$ in probability.

\begin{theorem}[Limiting spectral law]
\label{thm:bulk}
Let admissible triples $(d_1,d_2,M)$ satisfy
\begin{equation}
  d_2\to\infty,\qquad q\to0,\qquad \theta\to\theta_0\in[0,\infty).
  \label{eq:hyp}
\end{equation}
\begin{enumerate}
\item[(a)] $\mathbb{E}\,\tr(X^{k})\to\int x^{k}\,\dd\nu_{\theta_0}(x)$ for every $k$, and $\mathbb{E}\,\varrho(X)\Rightarrow\nu_{\theta_0}$.
\item[(b)] For every Lipschitz function $f$, $L_f:=\tr f(X)$ satisfies
  \begin{equation}
    \mathbb{P}\big(|L_f-\mathbb{E}L_f|\ge t\big)\le 2\,e^{-c\,d_2^{2}\,t^{2}/|f|_{\rm Lip}^{2}}
    \label{eq:conc}
  \end{equation}
  with an absolute constant $c>0$. Hence $\varrho(X)\Rightarrow\nu_{\theta_0}$ in probability, and almost surely along every summable sequence.
\end{enumerate}
\end{theorem}

Theorem~\ref{thm:bulk} imposes no condition on $d_1$ or on the ratio $d_1/d_2$. Since $q\theta=M^{-2}$, the assumption \eqref{eq:hyp} implies $M\to\infty$.

\begin{proof}
(a) Fix $k$. The sum in \eqref{eq:wish} contains a finite number of terms, each bounded by $\max(1,\theta)^k$. Terms with $g(\omega)\ge1$ carry the factor $d_2^{-2g}\to0$. The fixed-point-free permutations of genus zero correspond to the non-crossing partitions of $[k]$ without singletons, $\mathrm{NC}_{\ge2}(k)$, with the cycles playing the role of blocks, and $|\omega|-k/2=\sum_{B}(|B|-2)/2$. Hence
\begin{equation*}
  \mathbb{E}\,\tr(Z^{k})\longrightarrow\sum_{\pi\in\mathrm{NC}_{\ge2}(k)}\ \prod_{B\in\pi}\theta_0^{\,(|B|-2)/2},
\end{equation*}
which, by the relation between moments and free cumulants \cite{17,18}, is the $k$-th moment of $\nu_{\theta_0}$. For $\theta_0=0$ this is the semicircle law for centred Wishart matrices with $p/d_2\to\infty$, established for real matrices in~\cite{10} and for complex Gaussian matrices
in~\cite{12}. Since $1-\mu_2\le q+d_2^{-2}\to0$, Lemma~\ref{lem:transfer} implies the convergence of the moments of $X$. The limit measure has compact support and is therefore determined by its moments, which gives the desired weak convergence.

(b) Write $V=U\iota$, where $U$ is Haar distributed on $U(d_2M)$ and $\iota$ denotes the inclusion of the first $d_1$ coordinates. For a Lipschitz function $f$, $|\Tr f(X)-\Tr f(X')|\le|f|_{\rm Lip}\|X-X'\|_1$, by the Lidskii--Mirsky inequality for the ordered eigenvalues of Hermitian matrices \cite{19}. The partial trace is contractive in trace norm, and $\|VV^\dagger-V'V'^\dagger\|_1\le2\sqrt{2d_1}\,\|V-V'\|_F$, since $\|V\|_{\rm op}=1$ and the difference has rank at most $2d_1$. Therefore
\begin{equation}
  |L_f(V)-L_f(V')|\le 2\sqrt{2}\,\sqrt{M/d_2}\,|f|_{\rm Lip}\,\|V-V'\|_F ,
  \label{eq:lip}
\end{equation}
and the constant $\kappa_f:=2\sqrt2\sqrt{M/d_2}\,|f|_{\rm Lip}$ also works for $U\mapsto L_f(U\iota)$. Gaussian concentration for the Haar measure on $U(N)$, with $N=d_2M$ \cite{20} (Theorem 5.17) and \cite{21} (Corollary 4.4.28 with Lemma 4.4.29), gives the tail bound $2\exp(-cNt^2/\kappa_f^2)$, where $N/\kappa_f^2=d_2^2/(8|f|_{\rm Lip}^2)$, so that the environment dimension cancels. For a countable family of bounded Lipschitz functions in the unit ball that determines convergence, part~(a) and the tail bound \eqref{eq:conc} imply weak convergence in probability. Since the bound \eqref{eq:conc} is Gaussian in $d_2$, the Borel--Cantelli lemma gives almost sure convergence along every sequence with $\sum_{m}\exp(-c\,d_2(m)^2t^2)<\infty$ for all $t>0$. The condition $\sum_{m} d_2(m)^{-2}<\infty$ used in the statement is a convenient sufficient condition.
\end{proof}

\begin{corollary}[Uniform measure]
\label{cor:flat}
Let $M=d_1d_2$, so that $q=d_2^{-2}$ and $\theta=d_1^{-2}$.
\begin{enumerate}
\item[(i)] If $d_1,d_2\to\infty$ in an arbitrary manner, then $\mu_{2j}\to\Cat_j$, $\mathbb{E}\,\tr(X^{2j+1})\to0$, $\mathbb{E}\,\varrho(X)\Rightarrow\varrho_{\rm sc}$, and $\varrho(X)\Rightarrow\varrho_{\rm sc}$ almost surely along every summable sequence, in particular along every ray.
\item[(ii)] If $d_1\ge1$ is fixed and $d_2\to\infty$ through the integers, then almost surely $\varrho(X)$ converges weakly to the law of $d_1(y-1)$, $y\sim\mathrm{MP}_{1/d_1^2}$, supported on $[-2+1/d_1,\,2+1/d_1]$, and
  \begin{equation}
    m_k(d_1):=\lim_{d_2\to\infty}\mathbb{E}\,\tr(X^{k})
    =\sum_{b\ge1}\big|\mathrm{NC}_{\ge2}(k,b)\big|\,d_1^{-(k-2b)},
    \label{eq:mk}
  \end{equation}
  where $\mathrm{NC}_{\ge2}(k,b)$ is the set of non-crossing partitions of $[k]$ into $b$ blocks, none of them a singleton, and
  \begin{equation}
    \big|\mathrm{NC}_{\ge2}(k,b)\big|=\frac{1}{b}\binom{k-b-1}{b-1}\binom{k}{b-1}.
    \label{eq:krew}
  \end{equation}
  In particular $m_{2j}(d_1)=\Cat_j+Q_jd_1^{-2}+t_{20}d_1^{-4}+O(d_1^{-6})$ with
  \begin{equation}
    Q_j=\frac{j}{2}\binom{2j}{j-2},\qquad
    t_{20}=\frac14\binom{j+1}{3}\binom{2j}{j-3},
    \label{eq:Q}
  \end{equation}
  where $\binom{n}{r}=0$ for $r<0$, while $m_3=d_1^{-1}$ and $m_5=5d_1^{-1}+d_1^{-3}$.
\end{enumerate}
\end{corollary}

\begin{proof}
Both parts follow from Theorem~\ref{thm:bulk}, with $\theta_0=0$ in (i) and $\theta_0=d_1^{-2}$ in (ii). The sequence $d_2=1,2,\dots$ is summable. For $\theta_0=d_1^{-2}$, a partition $\pi$ contributes $\prod_{B}d_1^{2-|B|}=d_1^{-(k-2\#\pi)}$, which gives \eqref{eq:mk}. According to Kreweras \cite{22}, the number of non-crossing partitions of $[k]$ with $r_i$ blocks of size $i$ and $b$ blocks in total is $k!/[(k-b+1)!\prod_i r_i!]$. Summing over the types with $r_1=0$ we obtain $\frac{k!}{(k-b+1)!\,b!}$ times the number $\binom{k-b-1}{b-1}$ of compositions of $k$ into $b$ parts $\ge2$, which yields \eqref{eq:krew}. For $k=2j$ and $b=j,\,j-1,\,j-2$ this expression gives $\Cat_j$, $Q_j$ and $t_{20}$, respectively. Since $\mathrm{NC}_{\ge2}(k,b)$ is empty for $b\le0$, \eqref{eq:krew} is interpreted as zero there. This gives $Q_1=0$ and $t_{20}=0$ for $j\le2$.
\end{proof}

\begin{figure*}[t]
\centering
\includegraphics[width=\textwidth]{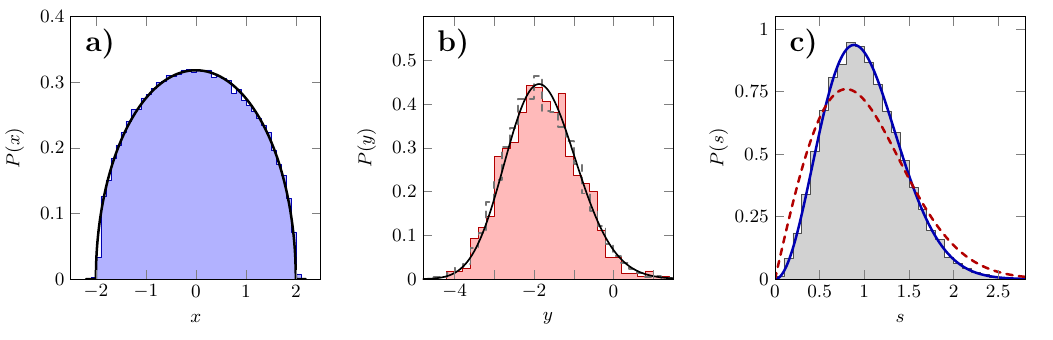}
\caption{Spectral properties of the rescaled non-unitality shift $X=\sqrt{d_1d_2M}\,S$ for random channels with $d_1=d_2=48$ and $M=d_1d_2$. (a) Density of the spectrum for $800$ channels ($38\,400$ eigenvalues, blue bars), compared with the semicircle law $\varrho_{\rm sc}(x)=\sqrt{4-x^2}/(2\pi)$ (black line). (b) Standardized largest eigenvalue $y=(\lambda_{\max}(X)-2-1/d_1)\,d_2^{2/3}(1+1/d_1)^{-4/3}$ for $800$ channels (red bars), and $(\lambda_{\max}-2)\,d_2^{2/3}$ for $6000$ GUE matrices of size $48$ (dashed grey outline), compared with the Tracy--Widom density \eqref{eq:TWdens} (black line). (c) Nearest-neighbour spacing distribution $P(s)$ of the unfolded eigenvalues of the same $800$ channels ($33\,639$ spacings, grey bars), compared with the GUE (blue solid) and GOE (red dashed) Wigner surmises.}
\label{fig:spectrum}
\end{figure*}

For $j\ge2$ the numbers $Q_j$ form the sequence A002055 of the OEIS \cite{23}, shifted as $Q_j=a(j+3)$, with offset $5$ and $Q_2=a(5)=1$. Note that for $M=t\,d_1d_2$ the scaling factor $\sqrt{d_1d_2M}$ reduces to $\sqrt t\,d_1d_2$, as in Lemma~3 of Ref.~\cite{4}. Theorem~\ref{thm:bulk} extends this result to arbitrary ratios of the dimensions, for any fixed $t>0$ with $td_1d_2$ an integer. For $t=1$ we recover Corollary~\ref{cor:flat}(i). The spectral density obtained numerically for $d_1=d_2=48$ is shown in Fig.~\ref{fig:spectrum}(a).

\begin{remark}[Necessity of the conditions \eqref{eq:hyp}]
\label{rem:sharp}
None of the conditions $d_2\to\infty$, $q\to0$ and $\theta_0<\infty$ can be dropped.
(i) At fixed $(d_1,d_2)$ and $M\to\infty$ we have $q,\theta\to0$, but $\mu_2\to1-d_2^{-2}$ by \eqref{eq:mu2}.
(ii) For $M=1$ the matrix $A$ is a rank-$d_1$ projector divided by $d_1$, $\theta=d_2/d_1=1/q$, and $X$ has eigenvalues $\sqrt\theta-\theta^{-1/2}$ (with multiplicity $d_1$) and $-\theta^{-1/2}$ (with multiplicity $d_2-d_1$). Thus $\mu_2=1-\theta^{-1}$ and $\mu_4=\theta-4+6\theta^{-1}-3\theta^{-2}$. Choosing $d_1=\lfloor\sqrt{d_2}\rfloor$ we obtain $d_2\to\infty$ and $q\to0$, but $\theta\to\infty$ and $\mu_4\to\infty$, while $\varrho(X)\Rightarrow\delta_0$.
(iii) The condition $q\to0$ is also needed: for $M=1$, even $d_2$ and $d_1=d_2/2$, we have $q=1/2$ and $\theta=2$, so by (ii) $\mu_2=1-\theta^{-1}=1/2$, whereas the second moment of $\nu_2$ equals $\kappa_2=1$.
\end{remark}

\section{Extreme eigenvalues}
\label{sec:edge}

We now study the extreme eigenvalues of $X$ and their fluctuations. Since $X$, given by \eqref{eq:reduction}, is a complex Hermitian random matrix without any further symmetry, one expects the statistics at the regular edge of the spectrum to be described by the Tracy--Widom cumulative
distribution function $F_2$ of the unitary class \cite{27},
given by the Fredholm determinant
\begin{equation}
  \begin{aligned}
    F_2(s)&=\det\big(\Id-K_{\rm Ai}\big)_{L^2(s,\infty)},\\
    K_{\rm Ai}(x,y)&=\frac{\mathrm{Ai}(x)\mathrm{Ai}'(y)-\mathrm{Ai}'(x)\mathrm{Ai}(y)}{x-y},
  \end{aligned}
  \label{eq:TW}
\end{equation}
where $\mathrm{Ai}$ is the Airy function. The corresponding
 density
\begin{equation}
  f_{\rm TW}(s)=F_2'(s),\qquad s\in\mathbb{R},
  \label{eq:TWdens}
\end{equation}
is shown in Fig.~\ref{fig:spectrum}(b). Its mean and standard deviation, evaluated numerically from \eqref{eq:TWdens}, are $-1.7711$ and $0.9018$. Equivalently, $F_2(s)=\exp\big(-\int_s^\infty (x-s)\,q(x)^2\,\mathrm{d}x\big)$, where $q$ is the Hastings--McLeod solution of the Painlevé II equation $q''(x)=xq(x)+2q(x)^3$ with $q(x)\sim\mathrm{Ai}(x)$ as $x\to+\infty$ \cite{27}.

Replacing $H$ in \eqref{eq:reduction} by its mean $\mathbb{E}H=Md_2\Id$ amounts to replacing $X$ by the matrix $Z$. We compare their operator norms for every ratio $d_1/d_2$, and their individual eigenvalues by means of the Loewner order when $d_1$ is small.

\begin{lemma}[Gaussian inputs]
\label{lem:gauss}
(i) For every admissible triple, almost surely,
\begin{equation}
  \frac{\widehat W\widehat W^\dagger}{d_1\,\lambda_{\max}(H)}\ \preceq\ A\ \preceq\
  \frac{\widehat W\widehat W^\dagger}{d_1\,\lambda_{\min}(H)} .
  \label{eq:sandwich}
\end{equation}
(ii) Let $\Gamma$ be an $r\times N$ complex Ginibre matrix with $\mathbb{E}|\Gamma_{ij}|^2=1$ and $2\le r\le N$, and denote by $s_{\max}(\Gamma)$ and $s_{\min}(\Gamma)$ its largest and $r$-th largest singular values. Then
\begin{equation}
  \mathbb{E}\,s_{\max}(\Gamma)\le\sqrt N+\sqrt r+\sqrt{\log r},
  \label{eq:gordonmax}
\end{equation}
and if $4r\le N$ and $128\log r\le N$, then
\begin{equation}
  \mathbb{E}\,s_{\min}(\Gamma)\ge\sqrt N-\sqrt r-5\sqrt{\log r}-1 .
  \label{eq:gordon}
\end{equation}
For every $t>0$, $\mathbb{P}\big(|s_\bullet(\Gamma)-\mathbb{E}\,s_\bullet(\Gamma)|\ge t\big)\le2e^{-t^{2}}$, $\bullet\in\{\max,\min\}$.
(iii) For $M=d_1d_2$, if $d_1\ge2$ and $d_2\to\infty$, then with probability tending to one, uniformly in $d_1$,
\begin{equation}
\begin{aligned}
  \lambda_{\max}(Z)&\le\ 2+\tfrac1{d_1}+O\big(\sqrt{\log d_2/d_2}\big),\\
  \lambda_{\min}(Z)&\ge-2+\tfrac1{d_1}-O\big(\sqrt{\log d_2/d_2}\big).
\end{aligned}
  \label{eq:Zedge}
\end{equation}
\end{lemma}

The proof of this lemma is given in Appendix~\ref{app:proofs}.

\begin{theorem}[Edge location]
\label{thm:edge}
Let $M=d_1d_2$ and let $d_1,d_2\to\infty$ in an arbitrary manner. Then $\lambda_{\max}(X)\to2$ and $\lambda_{\min}(X)\to-2$ in probability, hence $\sqrt{d_1d_2M}\,\|S\|_{\rm op}\to2$. All three convergences hold almost surely along every summable sequence.
\end{theorem}

\begin{proof}
\emph{Upper bounds.} Since $R$ is Hermitian, Lemma~\ref{lem:decouple} implies
\begin{equation}
  \mathbb{E}\,\|R\|_{\rm op}^{2}\le\mathbb{E}\,\Tr(R^{2})=d_2\,\mathbb{E}\,\tr(R^2)\le\frac{2}{d_2},
  \label{eq:Rop}
\end{equation}
uniformly in $d_1$. Weyl's inequality gives $|\lambda_{\max}(X)-\lambda_{\max}(Z)|\le\|R\|_{\rm op}=\OP(d_2^{-1/2})$, and the same holds for $\lambda_{\min}$. Combined with \eqref{eq:Zedge}, this yields $\mathbb{P}(\lambda_{\max}(X)>2+\varepsilon)\to0$ and $\mathbb{P}(\lambda_{\min}(X)<-2-\varepsilon)\to0$ for every $\varepsilon>0$. For the Wishart matrix $Z$ alone, the convergence of the largest eigenvalue to the edge in the regime $p/d_2\to\infty$ was stated in
Ref.~\cite{12} and proved in Ref.~\cite{11},
which covers complex entries.

\emph{Lower bounds.} Fix $\varepsilon>0$ and a bounded Lipschitz function $f\ge0$ supported in $(2-\varepsilon,2)$ with $\int f\,\dd\varrho_{\rm sc}>0$. By Corollary~\ref{cor:flat}(i) and \eqref{eq:conc}, $\mathbb{P}(\tr f(X)>0)\to1$, which forces an eigenvalue above $2-\varepsilon$. The lower edge is treated symmetrically. Along summable sequences, the almost sure weak convergence of Corollary~\ref{cor:flat}(i) and the portmanteau theorem \cite{28} give $\liminf\lambda_{\max}(X)\ge2$ and $\limsup\lambda_{\min}(X)\le-2$ almost surely.

\emph{Almost sure convergence.} By \eqref{eq:reduction}, $X+d_1\Id=d_2\,B(V)B(V)^\dagger$, where $B(V)=(V_1\cdots V_M)$ is the $d_2\times Md_1$ reshaping of $V$. Hence $g_\pm:=\sqrt{\lambda_{\max/\min}(X)+d_1}=\sqrt{d_2}\,s_{\max/\min}(B(V))$ is $\sqrt{d_2}$-Lipschitz in $V$ and invariant under scalar phases. Haar concentration on $U(d_2M)$, applied as in the proof of Theorem~\ref{thm:bulk}(b) with $N=d_1d_2^2$ and $\kappa^2=d_2$, gives
\begin{equation}
  \mathbb{P}\big(|g_\pm-a_\pm|\ge u\big)\le2e^{-c\,d_1d_2\,u^2},\qquad a_\pm:=\mathbb{E}\,g_\pm .
  \label{eq:haaredge}
\end{equation}
Put $b_\pm:=a_\pm^2-d_1$. Since $\lambda_{\max}(X)\to2$ in probability, we have $|g_+-\sqrt{d_1+2}|\le|\lambda_{\max}(X)-2|/\sqrt{d_1+2}=\oP(d_1^{-1/2})$. By \eqref{eq:haaredge}, $|g_+-a_+|=\OP((d_1d_2)^{-1/2})$. Hence the deterministic quantity $\sqrt{d_1}\,|a_+-\sqrt{d_1+2}|$ tends to $0$, which implies $b_+\to2$; likewise $b_-\to-2$. For fixed $t>0$ and large $m$ (such that $b_+\le3$), the event $|\lambda_{\max}(X)-b_+|>t$ implies $|g_+-a_+|\ge t/(2\sqrt{d_1+3+t})$. For an upper deviation this follows from the monotonicity of $\lambda\mapsto\sqrt{\lambda+d_1}$ and the mean value theorem, since the derivative of this function is at least $1/(2\sqrt{d_1+3+t})$ on $(-d_1,b_++t]$. A lower deviation below $-d_1$ is impossible, since $X+d_1\Id\succeq0$; otherwise it is treated in the same way. By \eqref{eq:haaredge} the probability of this event is at most $2e^{-c_td_2}$ with $c_t=ct^2/(4(4+t))$, which is summable when $\sum_{m}d_2(m)^{-2}<\infty$. The Borel--Cantelli lemma and the limit $t\downarrow0$ give $\lambda_{\max}(X)\to2$ almost surely, and analogously $\lambda_{\min}(X)\to-2$.
\end{proof}

\begin{corollary}[Trace norm]
\label{cor:tracenorm}
Let $M=d_1d_2$ and let $d_1,d_2\to\infty$ in an arbitrary manner. Then $d_1\|S\|_1\to8/(3\pi)$ in probability, and almost surely along every summable sequence.
\end{corollary}

\begin{proof}
We have $\|S\|_1=d_2\,\tr|X|/\sqrt{d_1d_2M}=\tr|X|/d_1$. Consider the bounded Lipschitz function $f(x)=\min(|x|,3)$. On the event $\{\|X\|_{\rm op}\le3\}$ we have $\tr|X|=\tr f(X)$, and by Theorem~\ref{thm:edge} this event has probability tending to one and holds from some index on, almost surely along summable sequences. By Theorem~\ref{thm:bulk}(b) with $\theta_0=0$, $\tr f(X)\to\int f\,\dd\varrho_{\rm sc}=\int|x|\,\dd\varrho_{\rm sc}=8/(3\pi)$ in both senses.
\end{proof}

As an application, consider the trace distance $\tfrac12\|S\|_1$ between the image of the maximally mixed state under a generic channel and the maximally mixed output state. It decreases as $4/(3\pi d_1)$. For comparison, the trace distance between a random Hilbert--Schmidt state and the maximally mixed state tends to $3\sqrt3/(4\pi)\simeq0.41$, while the distance between two such independent states tends to $1/4+1/\pi$ \cite{29}.

To describe the fluctuations we use the law of the regular edge of the spectrum of the complex null Wishart matrix with identity covariance. Put $\mu:=(\sqrt p+\sqrt{d_2})^2$ and $\sigma:=(\sqrt p+\sqrt{d_2})\,(p^{-1/2}+d_2^{-1/2})^{1/3}$.

\begin{lemma}[Edge of the Wishart spectrum \cite{30,31}]
\label{lem:tw}
Let $d_2\to\infty$, with either $p/d_2=c\ge1$ fixed or $p/d_2\to\infty$. Then $(\lambda_{\max}(\widehat W\widehat W^\dagger)-\mu)/\sigma\Rightarrow F_2$.
\end{lemma}

For a fixed ratio this is Theorem~1.6 of Johansson \cite{30}. For $p/d_2\to\infty$ it follows from the analysis of the complex case by El~Karoui
 \cite{31}, where the result is stated with the centring and scale $\tilde\mu,\tilde\sigma$ obtained by replacing $(p,d_2)$ with $(p+\tfrac12,d_2+\tfrac12)$. These shifts are inessential. For bounded $a,b$, denote by $\mu_{a,b},\sigma_{a,b}$ the constants evaluated at $(p+a,d_2+b)$. Since $\mu_{a,b}-\mu=O(1+\sqrt{p/d_2})$ while $\sigma\ge\sqrt p\,d_2^{-1/6}$, we have $|\mu_{a,b}-\mu|/\sigma=O(d_2^{-1/3})$ and $\sigma_{a,b}/\sigma\to1$, so Slutsky's theorem gives the form stated above. The accuracy of such refined centrings and scalings of the Tracy--Widom approximation for white Wishart matrices was analysed by Ma \cite{32} in the real case and by El~Karoui \cite{33} in the complex case. For the uniform measure $\sqrt{d_2/p}=1/d_1$, so that
\begin{equation}
  \frac{\lambda_{\max}(Z)-(2+\tfrac1{d_1})}{d_2^{-2/3}(1+\tfrac1{d_1})^{4/3}}
  =\frac{\lambda_{\max}(\widehat W\widehat W^\dagger)-\mu}{\sigma}
  \label{eq:Zstand}
\end{equation}
is an identity, by the definition \eqref{eq:Z}.

\begin{theorem}[Small input dimension]
\label{thm:smalld1}
Let $M=d_1d_2$ and $d_2\to\infty$, with $d_1\ge1$ fixed or varying arbitrarily subject to $d_1=o(d_2^{1/3})$.
\begin{enumerate}
\item[(a)] Tracy--Widom fluctuations of $\beta=2$ hold about $2+1/d_1$:
  \begin{equation}
    \frac{\lambda_{\max}(X)-\big(2+\tfrac1{d_1}\big)}
         {d_2^{-2/3}\,(1+\tfrac1{d_1})^{4/3}}\;\Longrightarrow F_2 .
    \label{eq:twsmall}
  \end{equation}
\item[(b)] $\|X\|_{\rm op}=\lambda_{\max}(X)$ with probability tending to one, so \eqref{eq:twsmall} holds for $\sqrt{d_1d_2M}\,\|S\|_{\rm op}$.
\item[(c)] At fixed $d_1$, $\lambda_{\max}(X)\to2+1/d_1$ and $\lambda_{\min}(X)\to-2+1/d_1$ almost surely as $d_2\to\infty$ through the integers.
\end{enumerate}
\end{theorem}

For growing $d_1$ the offset is significant at the scale of the fluctuations, since $1/d_1\gg d_2^{-2/3}$. Centring \eqref{eq:twsmall} at $2$ instead of $2+1/d_1$ would make the rescaled quantity diverge.

\begin{proof}
\emph{Reduction.} Every subsequence has a further subsequence along which $d_1$ is constant or tends to infinity. The limits in (a) and (b) do not depend on $d_1$, so it suffices to treat these two cases. In (c), $d_1$ is fixed.

\emph{The case $d_1=1$.} The upper-edge and Marchenko--Pastur statements in this case are classical induced-state results \cite{15};
 the argument is included for completeness. In this case $H=\|W\|^2$ is a scalar with Gamma law of shape $d_2^2$ and unit scale, $p=d_2$, and equation \eqref{eq:reduction} gives $X+\Id=(d_2^2/H)(Z+\Id)$ with $Z+\Id=\widehat W\widehat W^\dagger/d_2$. Chebyshev's inequality gives $\mathbb{P}(|H/d_2^2-1|>\varepsilon)\le\varepsilon^{-2}d_2^{-2}$ for every $\varepsilon>0$, so that $|d_2^2/H-1|=\OP(d_2^{-1})$, and $d_2^2/H\to1$ almost surely along $d_2=1,2,\dots$ by the Borel--Cantelli lemma. Let $x_i$ and $z_i$ denote the ordered eigenvalues of $X$ and $Z$. Then $x_i-z_i=(d_2^2/H-1)(z_i+1)$ with $z_i+1\ge0$. Lemma~\ref{lem:gauss}(ii), applied to $\widehat W$ with $r=N=d_2$, gives $z_{\max}+1=s_{\max}(\widehat W)^2/d_2=\OP(1)$, hence $\sup_i|x_i-z_i|=\OP(d_2^{-1})$. This coincides with the estimate $\sup_i|x_i-z_i|=\OP(d_1/d_2)$ obtained below for $d_1\ge2$, and part~(a) follows as below. For (b), $X+\Id\succeq0$ gives $\lambda_{\min}(X)\ge-1$, while $\lambda_{\max}(X)\to3$ in probability by (a). For (c), Corollary~\ref{cor:flat}(ii) with $d_1=1$ shows that $\varrho(X)$ converges almost surely to the law of $y-1$, $y\sim\mathrm{MP}_1$, which assigns positive mass to every neighbourhood of $-1$ and of $3$. The portmanteau theorem gives $\limsup\lambda_{\min}(X)\le-1$ and $\liminf\lambda_{\max}(X)\ge3$ almost surely. Lemma~\ref{lem:gauss}(ii) with deviation $\sqrt{3\log d_2}$ gives $s_{\max}(\widehat W)\le2\sqrt{d_2}+\sqrt{\log d_2}+\sqrt{3\log d_2}$ with probability at least $1-2d_2^{-3}$, so that $\limsup\lambda_{\max}(X)\le3$ almost surely, by the Borel--Cantelli lemma and $d_2^2/H\to1$. Together with $\lambda_{\min}(X)\ge-1$, this gives $\lambda_{\max}(X)\to3$ and $\lambda_{\min}(X)\to-1$ almost surely. In the rest of the proof we assume $d_1\ge2$.

\emph{Pinching.} Let $x_i$ and $z_i$ be the ordered eigenvalues of $X$ and $Z$. Relation \eqref{eq:sandwich} and the Weyl monotonicity, together with $x_i+d_1=d_2\lambda_i(d_1A)$ and $z_i+d_1=\lambda_i(\widehat W\widehat W^\dagger)/(d_1d_2)$, imply that $x_i+d_1\in(z_i+d_1)\,[Md_2/\lambda_{\max}(H),\,Md_2/\lambda_{\min}(H)]$. Hence
\begin{equation}
  \begin{gathered}
  \sup_i|x_i-z_i|\le(z_{\max}+d_1)\,\eta,\\
  \eta:=\max_\pm\Big|\frac{Md_2}{\lambda_{\min/\max}(H)}-1\Big| .
  \end{gathered}
  \label{eq:coupling}
\end{equation}
Fix $K\ge1$ and apply Lemma~\ref{lem:gauss}(ii) with deviation $K$ to $W^\dagger$ ($r=d_1$, $N=Md_2=d_1d_2^2$) and to $\widehat W$ ($r=d_2$, $N=p=d_1^2d_2$). For $d_2$ larger than a threshold depending only on $K$, the following statements hold with probability at least $1-8e^{-K^2}$. With $u:=(\sqrt{d_1}+5\sqrt{\log d_1}+1+K)/(d_2\sqrt{d_1})\le6(K+1)/d_2$, both ratios $Md_2/\lambda_{\min/\max}(H)$ belong to $[(1+u)^{-2},(1-u)^{-2}]\subset[1-2u,1+8u]$ (since $u\le\tfrac12$). Moreover $s_{\max}(\widehat W)\le\sqrt p+\sqrt{d_2}+\sqrt{\log d_2}+K$ and $s_{\min}(\widehat W)\ge\sqrt p-\sqrt{d_2}-c_2$, with $c_2:=5\sqrt{\log d_2}+1+K$. Using $\sqrt p=d_1\sqrt{d_2}$ we obtain
\begin{equation}
  \begin{gathered}
  \eta\le\frac{48(K+1)}{d_2},\qquad z_{\max}+d_1\le4d_1,\\
  z_{\min}\ge-2+\frac1{d_1}-\frac{2c_2}{\sqrt{d_2}},
  \end{gathered}
  \label{eq:pinchP}
\end{equation}
uniformly in $d_1\ge2$. (The last bound follows from $z_{\min}=d_1(y-1)$, where $y:=s_{\min}(\widehat W)^2/p$, and from $y\ge(1-w)^2$ with $w=(1+c_2/\sqrt{d_2})/d_1$, so that $z_{\min}\ge-2d_1w+d_1w^2$.) Hence $\sup_i|x_i-z_i|=\OP(d_1/d_2)$ uniformly in $d_1$.

(a) The ratio $p/d_2=d_1^2$ is either fixed or tends to infinity, so Lemma~\ref{lem:tw} and \eqref{eq:Zstand} imply \eqref{eq:twsmall} for $\lambda_{\max}(Z)$. The scale is at least $d_2^{-2/3}$, and $\OP(d_1/d_2)=\oP(d_2^{-2/3})$ because $d_1=o(d_2^{1/3})$. Slutsky's theorem transfers the limit to $X$.

(b) By \eqref{eq:pinchP}, $x_{\min}\ge-2+1/d_1-\OP(\sqrt{\log d_2/d_2})$, while by (a) $x_{\max}=2+1/d_1+\OP(d_2^{-2/3})$. Thus $x_{\max}+x_{\min}\ge2/d_1-\OP(\sqrt{\log d_2/d_2})$, which is positive with probability tending to one, since $\sqrt{\log d_2/d_2}=o(1/d_1)$.

(c) Take $K=\sqrt{3\log d_2}$. The thresholds on $d_2$ used above are $d_2\ge12(K+1)$ and $5\sqrt{\log d_2}+1+K\le\sqrt{d_2}$, which hold for this choice of $K$ and all large $d_2$. The exceptional probabilities $8d_2^{-3}$ are summable, so by the Borel--Cantelli lemma $\sup_i|x_i-z_i|=O(\sqrt{\log d_2}/d_2)$ almost surely. On the same events, the bounds on $s_{\max}(\widehat W)$ and $s_{\min}(\widehat W)$ give $z_{\max}\le2+1/d_1+O(\sqrt{\log d_2/d_2})$ and $z_{\min}\ge-2+1/d_1-O(\sqrt{\log d_2/d_2})$, as in the proof of Lemma~\ref{lem:gauss}(iii). Hence $\limsup x_{\max}\le2+1/d_1$ and $\liminf x_{\min}\ge-2+1/d_1$ almost surely. Corollary~\ref{cor:flat}(ii) and the portmanteau theorem give the complementary bounds $\liminf x_{\max}\ge2+1/d_1$ and $\limsup x_{\min}\le-2+1/d_1$, which proves (c). The almost sure limits of the extreme eigenvalues of $\widehat W\widehat W^\dagger/p$ also follow from Theorem~7.1 of Ref.~\cite{34}, which treats complex Gaussian entries.
\end{proof}

The pinching argument works only for $d_1=o(d_2^{1/3})$. To go beyond this regime we estimate the remainder $R=Z-X$ directly in operator norm. The Frobenius identity \eqref{eq:trR2} gives only $\|R\|_{\rm op}=\OP(d_2^{-1/2})$ [Eq.~\eqref{eq:Rop}], whereas conditioning on $V$ leads to the following stronger bound.

\begin{lemma}[Operator norm of the remainder]
\label{lem:Rop}
Let $M=d_1d_2$ and $d_2\to\infty$ with $d_1/\log d_2\to\infty$, without any restriction on the ratio $d_1/d_2$. Then
\begin{equation}
  \|R\|_{\rm op}=\OP\Big(\frac{\sqrt{\log d_2}}{d_2}\Big).
  \label{eq:Roplog}
\end{equation}
\end{lemma}

The proof is given in Appendix~\ref{app:proofs}. Conditionally on $V$, the remainder has the law of a sum of $d_1d_2^2$ independent centred matrices. After truncating each summand in operator norm, we control the sum by the matrix Bernstein inequality \cite{35}. The rate \eqref{eq:Roplog} is $\oP(d_2^{-2/3})$, which suffices to transfer the Tracy--Widom laws from $Z$ to $X$.

\begin{theorem}[Largest eigenvalue]
\label{thm:upper}
Let $M=d_1d_2$ and $d_2\to\infty$, with $d_1\ge1$ fixed or varying arbitrarily. Then \eqref{eq:twsmall} holds. In particular, if $d_1/d_2^{2/3}\to\infty$, for instance at a fixed positive ratio $d_1/d_2$, then $(\lambda_{\max}(X)-2)\,d_2^{2/3}\Rightarrow F_2$.
\end{theorem}

\begin{proof}
It suffices to prove the convergence separately along the indices with $d_1\le d_2^{1/4}$ and along those with $d_1>d_2^{1/4}$, for each of the two sets that contains infinitely many indices. On the first set $d_1=o(d_2^{1/3})$, and Theorem~\ref{thm:smalld1}(a) applies. On the second set $d_1/\log d_2\to\infty$, so Lemma~\ref{lem:Rop} gives $\|R\|_{\rm op}=\oP(d_2^{-2/3})$, while Lemma~\ref{lem:tw} with $p/d_2=d_1^2\to\infty$ and \eqref{eq:Zstand} give \eqref{eq:twsmall} for $\lambda_{\max}(Z)$. Weyl's inequality, $|\lambda_{\max}(X)-\lambda_{\max}(Z)|\le\|R\|_{\rm op}$, and Slutsky's theorem transfer this result to $X$. If $d_1/d_2^{2/3}\to\infty$, then $1/d_1=o(d_2^{-2/3})$ and $(1+1/d_1)^{4/3}\to1$.
\end{proof}

\begin{theorem}[Smallest eigenvalue]
\label{thm:lower}
Let $M=d_1d_2$, $d_2\to\infty$ and $d_1\ge2$, fixed or varying arbitrarily. Then
\begin{equation}
  \frac{-\lambda_{\min}(X)-\big(2-\tfrac1{d_1}\big)}
       {d_2^{-2/3}\,(1-\tfrac1{d_1})^{4/3}}\;\Longrightarrow F_2 .
  \label{eq:twmin}
\end{equation}
In particular, if $d_1/d_2^{2/3}\to\infty$, for instance at a fixed positive ratio $d_1/d_2$, then $(-\lambda_{\min}(X)-2)\,d_2^{2/3}\Rightarrow F_2$.
\end{theorem}

\begin{proof}
Put $\mu_-:=(\sqrt p-\sqrt{d_2})^2$ and $\sigma_-:=(\sqrt p-\sqrt{d_2})\,(d_2^{-1/2}-p^{-1/2})^{1/3}$, both positive since $p=d_1^2d_2\ge4d_2$. The difference $d_2^{-1/2}-p^{-1/2}$ in $\sigma_-$ is also positive; with a sum in its place the identity displayed below would fail. Theorem~I.1.1 of Feldheim and Sodin \cite{36}, applied with $\beta=2$ to the $d_2\times p$ matrix $\widehat W$, gives $(\mu_--\lambda_{\min}(\widehat W\widehat W^\dagger))/\sigma_-\Rightarrow F_2$. In their notation $M(N)=d_2$ and $N=p$. The hypotheses $d_2\to\infty$ and $\limsup d_2/p=\limsup d_1^{-2}\le1/4<1$ are satisfied, the complex Gaussian entries of unit variance correspond to their Example~I.3.1, and it suffices to pass to subsequences along which $p$ is strictly increasing to obtain convergence in law. For Gaussian entries this lower-edge law was obtained earlier in
\cite{37}, as indicated in Ref.~\cite{36}. From \eqref{eq:Z} and $\sqrt{d_2p}=d_1d_2$, one checks identically that
\begin{equation*}
  \frac{-\lambda_{\min}(Z)-\big(2-\tfrac1{d_1}\big)}{d_2^{-2/3}(1-\tfrac1{d_1})^{4/3}}
  =\frac{\mu_--\lambda_{\min}(\widehat W\widehat W^\dagger)}{\sigma_-}.
\end{equation*}
The scale in \eqref{eq:twmin} is at least $2^{-4/3}d_2^{-2/3}$. As in the proof of Theorem~\ref{thm:upper}, it suffices to treat separately the indices with $d_1\le d_2^{1/4}$ and those with $d_1>d_2^{1/4}$. On the first set, the estimate $\sup_i|x_i-z_i|=\OP(d_1/d_2)$ from the proof of Theorem~\ref{thm:smalld1}, which is uniform in $d_1\ge2$ and controls each eigenvalue, gives an error $\oP(d_2^{-2/3})$. On the second set, Lemma~\ref{lem:Rop} and Weyl's inequality give $|\lambda_{\min}(X)-\lambda_{\min}(Z)|\le\|R\|_{\rm op}=\oP(d_2^{-2/3})$. Slutsky's theorem transfers the limit to $X$. If $d_1/d_2^{2/3}\to\infty$, then $1/d_1=o(d_2^{-2/3})$ and $(1-1/d_1)^{4/3}\to1$.
\end{proof}

\begin{remark}
\label{rem:d1ge2}
The restriction $d_1\ge2$ is necessary. For $d_1=1$ the Wishart matrix $\widehat W\widehat W^\dagger$ is square, the scale in \eqref{eq:twmin} vanishes, and $X+\Id\succeq0$ forces $\lambda_{\min}(X)\ge-1$. The smallest eigenvalue then lies at the hard edge of the spectrum. Since $\lambda_{\min}(X)+1=(d_2^2/H)\,\lambda_{\min}(\widehat W\widehat W^\dagger)/d_2$ and $d_2\lambda_{\min}(\widehat W\widehat W^\dagger)$ follows the exponential law of unit mean \cite{38}, $d_2^2(\lambda_{\min}(X)+1)$ converges in law to the exponential distribution of unit mean. Combining the two edge laws in this way extends Theorem~\ref{thm:smalld1}(b) to $d_1=o(d_2^{2/3})$, as stated in Corollary~\ref{cor:norm}.
\end{remark}

\begin{corollary}[Operator norm]
\label{cor:norm}
Let $M=d_1d_2$, $d_2\to\infty$, $d_1\ge2$ and $d_1=o(d_2^{2/3})$. Then $\|X\|_{\rm op}=\lambda_{\max}(X)$ with probability tending to one, and \eqref{eq:twsmall} holds for $\sqrt{d_1d_2M}\,\|S\|_{\rm op}$.
\end{corollary}

\begin{proof}
By Theorems~\ref{thm:upper} and \ref{thm:lower}, $\lambda_{\max}(X)+\lambda_{\min}(X)=2/d_1+\OP(d_2^{-2/3})$, which is positive with probability tending to one when $d_1=o(d_2^{2/3})$.
\end{proof}

It is interesting to study the operator norm beyond the regime of Corollary~\ref{cor:norm}. If $d_1$ is not $o(d_2^{2/3})$, the gap $2/d_1$ between the centres of the edge distributions is not large compared with their widths. To characterize $\|X\|_{\rm op}=\max\{\lambda_{\max}(X),-\lambda_{\min}(X)\}$, the marginal distributions obtained in Theorems~\ref{thm:upper} and \ref{thm:lower} are therefore insufficient. The joint law of the two edges is given by the following theorem.

\begin{theorem}[Joint edge law and operator norm]
\label{thm:joint}
Let $M=d_1d_2$, $d_2\to\infty$ and $d_1\ge2$, fixed or varying arbitrarily. The standardized extreme eigenvalues on the left-hand sides of \eqref{eq:twsmall} and \eqref{eq:twmin} converge jointly in distribution to independent random variables $\xi_+$ and $\xi_-$, both with distribution function $F_2$. If, moreover, $d_1/d_2^{2/3}\to c\in(0,\infty]$, then, with $\delta:=1/c$ and $1/\infty=0$,
\begin{equation}
 d_2^{2/3}\big(\|X\|_{\rm op}-2\big)\Rightarrow\max(\xi_++\delta,\,\xi_--\delta),
 \label{eq:normjoint}
\end{equation}
and the distribution function of this limit is
\begin{equation}
 F_{\rm norm}(t)=F_2(t-\delta)\,F_2(t+\delta).
 \label{eq:Fnorm}
\end{equation}
In particular, $F_{\rm norm}=F_2^2$ for a fixed positive ratio $d_1/d_2$.
\end{theorem}

The proof, given in Appendix~\ref{app:jointedges}, adapts the determinantal argument used for the GUE \cite{48,49} to the Laguerre unitary ensemble formed by the eigenvalues of $\widehat W\widehat W^\dagger$, and transfers the result to $X$ as in the proofs of Theorems~\ref{thm:upper} and~\ref{thm:lower}. For complex Wishart matrices, the asymptotic independence of the two soft edges was proved for $p/d_2^3\to\infty$, that is for $d_1/d_2\to\infty$, in Ref.~\cite{47}. For a fixed ratio $p/d_2$, that is for fixed $d_1\ge2$, it was obtained in Ref.~\cite{BCZ12} from a partial differential equation for the joint distribution, and in Theorem~4 of Ref.~\cite{HHN16} by a similar determinantal argument. The argument of Appendix~\ref{app:jointedges} applies to every $d_1\ge2$, that is to every $p=d_1^2d_2\ge4d_2$, and thus covers all these cases at once. In particular, it covers the intermediate regime in which $d_1\to\infty$ with $d_1/d_2$ bounded, which to our knowledge was not treated before. This regime contains all cases of \eqref{eq:normjoint} with finite $c$. For $d_1=o(d_2^{2/3})$ the upper edge governs the norm: for $d_1\ge2$ this is Corollary~\ref{cor:norm}, and for $d_1=1$, where the lower edge is a hard edge (Remark~\ref{rem:d1ge2}), it is Theorem~\ref{thm:smalld1}(b).

To compare the theoretical predictions with numerical results, consider channels with $d_1=d_2=d$. Figure~\ref{fig:spectrum}(b) shows the rescaled largest eigenvalue, as in \eqref{eq:twsmall}, for $800$ channels with $d=48$, together with $6000$ GUE matrices of the same size. The sample means are $-1.81$ for channels and $-1.80$ for GUE, about $1.2$ and $2.1$ standard errors below the Tracy--Widom mean $-1.7711$ \cite{26}, while they differ from each other by $0.4$ combined standard errors. The standard deviations are $0.90$ and $0.91$, compared with $0.90$ for the Tracy--Widom law. The shift of the GUE mean is consistent with the finite-size corrections to the Tracy--Widom limit, which are of order $d^{-2/3}$ in the rescaled variable. Thus, at finite $d$, the comparison with the GUE of the same size is more instructive than the comparison with the limit.

We also generated channels for $d=16$, $24$, $32$, $48$ and $64$, with between $150$ and $1200$ realizations per dimension, together with GUE matrices of each size. The sample means $\langle\lambda_{\max}(X)\rangle$ are close to the values obtained by inserting the Tracy--Widom mean into \eqref{eq:twsmall}, namely $2+1/d-1.7711\,d^{-2/3}(1+1/d)^{4/3}$. The rescaled means are compatible with a constant, and the widths of the rescaled channel distributions are slightly smaller than those of the GUE. The convergence in law stated in Theorem~\ref{thm:upper} does not imply convergence of the means or the variances.

A finer comparison is obtained by comparing $X$ and $Z$ for each realization. The mean of $(\lambda_{\max}(X)-\lambda_{\max}(Z))\,d^{2/3}$ is close to zero, and the fluctuations of this difference decrease with $d$. To interpret this, recall that $X$ is traceless, whereas $\tr Z=(\Tr H-pd_2)/(d_2\sqrt{d_2p})$ depends only on $H$. By Lemma~\ref{lem:decouple}(i), $\tr Z$ is independent of $X$. Its standard deviation, $d_2^{-1/3}$ in units of the Tracy--Widom scale, is the same as for the normalized trace of a GUE matrix. Subtracting $\tr(Z)\Id$ from each realization of $Z$ strongly reduces the fluctuations of the difference, and the widths of the rescaled distributions of $X$ and of the traceless Wishart matrix then coincide. Since $\tr Z$ has zero mean and is independent of $X$, the comparison of the mean values is not affected.

After centring and rescaling each data set by its own mean and standard deviation, the two-sample Kolmogorov--Smirnov distances between $700$ channel samples and $6000$ samples of the largest eigenvalue of a GUE matrix of size $d_2$ are $0.0283$, $0.0169$ and $0.0292$ for $(d_1,d_2)=(32,64)$, $(48,48)$ and $(64,32)$, respectively. For two samples of these sizes drawn from a common law and standardized in the same way, simulations give a distance with median between $0.024$ and $0.026$ and $95$th percentile between $0.036$ and $0.038$, for normal, Gumbel and GUE-shaped laws. The observed distances are therefore of the size expected from sampling fluctuations alone. This comparison concerns only the shapes of the distributions, not their centring or scale.

Finally, we analyse numerically the remainder $R=Z-X$ of Lemma~\ref{lem:decouple}. For $d=8,\dots,96$ the mean of $d\,\|R\|_{\rm op}$ is about $2.5$, whereas $d(\mathbb{E}\,\tr R^2)^{1/2}\to\sqrt2$ by \eqref{eq:trR2}. The operator norm is thus about $1.8$ times the root-mean-square eigenvalue, close to the factor $2$ expected for a semicircle-like spectrum. This is a numerical observation. The bound of Lemma~\ref{lem:Rop} gives only $\OP(\sqrt{\log d_2}/d_2)$ for $\|R\|_{\rm op}$ and does not determine this constant. The remainder is therefore not negligible at the sizes studied, although its influence on the largest eigenvalue is markedly reduced after subtraction of the scalar part. These data concern a pre-asymptotic regime, and agreement of the means alone is not a quantitative test of Theorem~\ref{thm:upper}.

For fixed input dimensions $d_1=2$ and $3$, Table~\ref{tab:fixed} shows the moments obtained numerically and the limits \eqref{eq:mk}. The deviations are of the order of the statistical errors. The evaluation of \eqref{eq:EtrA_char} and \eqref{eq:J} at $d_2=400$ gives relative corrections below $10^{-4}$, so the deviations are mainly statistical. In particular, the third moment $m_3=1/d_1$, which vanishes for the semicircle law, is reproduced correctly. The means of the extreme eigenvalues agree with \eqref{eq:twsmall} and \eqref{eq:twmin} within statistical errors. The mean of the smallest eigenvalue, relative to $-2+1/d_1$, is displaced towards the interior of the support by more than $30$ standard errors.

\begin{table}[t]
\caption{Fixed input dimension, $d_2=400$, 300 channels for each $d_1$: estimated moments $\mathbb{E}\,\tr(X^k)$ and the means of the extreme eigenvalues. Standard errors are given in parentheses, in units of the last digits. For the moments, the ``theory'' column gives the limits $m_k(d_1)$ of Eq.~\eqref{eq:mk}. For $\langle\lambda_{\max}\rangle$ and $\langle\lambda_{\min}\rangle$ it gives the values $2+1/d_1-1.7711\,d_2^{-2/3}(1+1/d_1)^{4/3}$ and $-2+1/d_1+1.7711\,d_2^{-2/3}(1-1/d_1)^{4/3}$ suggested by the limit laws \eqref{eq:twsmall} and \eqref{eq:twmin}. These are asymptotic extrapolations rather than exact finite-size predictions. An entry $0$ in parentheses means that the standard error is below $0.5$ in the last digit shown.}
\label{tab:fixed}
\footnotesize
\begin{ruledtabular}
\begin{tabular}{l r r r r}
 & \multicolumn{2}{c}{$d_1=2$} & \multicolumn{2}{c}{$d_1=3$} \\
 & estim. & theory & estim. & theory \\
\hline
$\mu_2$ & 1.000 (0) & 1 & 1.000 (0) & 1 \\
$\mu_3$ & 0.500 (0) & 0.5 & 0.333 (0) & 0.333 \\
$\mu_4$ & 2.248 (1) & 2.250 & 2.110 (1) & 2.111 \\
$\mu_5$ & 2.622 (3) & 2.625 & 1.702 (2) & 1.704 \\
$\mu_6$ & 7.304 (8) & 7.313 & 6.010 (6) & 6.012 \\
$\langle\lambda_{\max}\rangle$ & 2.444 (2) & 2.444 & 2.285 (1) & 2.285 \\
$\langle\lambda_{\min}\rangle$ & $-1.487$ (0) & $-1.487$ & $-1.647$ (1) & $-1.648$ \\
\end{tabular}
\end{ruledtabular}
\end{table}

The spacing statistics of the unfolded eigenvalues of $X$ point to the same conclusion. Figure~\ref{fig:spectrum}(c) shows that the nearest-neighbour spacing distribution of the same $800$ channels with $d=48$ is well described by the Wigner surmise for the Gaussian unitary ensemble, and that the surmise for the Gaussian orthogonal ensemble is clearly rejected. Each spectrum was unfolded with the semicircle distribution function, and the $33\,639$ spacings between consecutive eigenvalues of $X$ in $[-1.6,1.6]$ were normalized to unit mean. Their Kolmogorov--Smirnov distance is $0.003$ to the GUE surmise and $0.067$ to the GOE surmise, and their variance, $0.181$, is close to the value $0.178$ for the GUE surmise, compared with $0.273$ for the GOE surmise. The Wigner surmise approximates the GUE spacing law but is not the exact sine-kernel density, and the spacings of one spectrum are correlated, so this comparison is descriptive. The spectral fluctuations of the non-unitality shift are therefore consistent with the GUE ensemble, as expected for a complex Hermitian matrix without time-reversal symmetry.

\section{Superdecoherence: deviation from bistochasticity}
\label{sec:classical}

We now turn to the classical analogue of the non-unitality shift. Superdecoherence of a quantum operation $\Phi$ in fixed bases of the input and output states gives a stochastic matrix $T$ of size $d_2\times d_1$, with entries $T_{ij}:=\langle i|\Phi(|j\rangle\langle j|)|i\rangle$, whose columns sum to one. Such ensembles were studied in Ref.~\cite{4}, while superdecoherence of random generators of Markovian dynamics was analysed in~\cite{39}. Stochastic matrices arising from memoryless quantum dynamics were studied in~\cite{40}. If $\Phi(\Id_{d_1}/d_1)=\Id_{d_2}/d_2$, the sum of the elements in each row of $T$ equals $d_1/d_2$. For $d_1=d_2$ the matrix is then bistochastic. To characterize the departure from this property we introduce the vector
\begin{equation}
  s_i:=\frac{1}{d_1}\sum_{j=1}^{d_1}T_{ij}-\frac{1}{d_2}=\langle i|\Phi(\Id_{d_1}/d_1)|i\rangle-\frac{1}{d_2}=S_{ii},
  \label{eq:si}
\end{equation}
which constitutes the diagonal of the non-unitality shift. Here $s=(s_1,\dots,s_{d_2})$ and $\|s\|_1=\sum_i|s_i|$.

\begin{proposition}[Classical deviation]
\label{prop:classical}
(a) For every admissible triple with $d_2\ge2$ and every $i$, $\mathbb{E}X_{ii}=0$,
\begin{equation}
  \mathbb{E}X_{ii}^2=\frac{\mu_2}{d_2+1},\qquad
  \mathbb{E}X_{ii}^3=\frac{2\,\mathbb{E}\,\tr(X^3)}{(d_2+1)(d_2+2)},
  \label{eq:classmom}
\end{equation}
so that
\begin{equation*}
  \mathbb{E}\,s_i^2=\frac{\mathbb{E}\,\Tr(S^2)}{d_2(d_2+1)}=\frac{(d_2-1)(Md_2-d_1)}{d_1d_2^2\big((Md_2)^2-1\big)}.
\end{equation*}
(b) Let $M=d_1d_2$ and $d_2\to\infty$. Then
\begin{equation*}
  d_1d_2^{3/2}\,s_i=\sqrt{d_2}\,X_{ii}\Rightarrow N(0,1),
\end{equation*}
and
\begin{equation*}
  d_1\sqrt{d_2}\;\mathbb{E}\,\|\mathrm{diag}\,S\|_1\to\sqrt{\frac{2}{\pi}} .
\end{equation*}
\end{proposition}

\begin{proof}
(a) For $U\in U(d_2)$, the matrix $(U\otimes\Id_M)V$ is again a Haar isometry, which sends $S$ to $USU^\dagger$. Hence $X_{ii}$ has the same law as $\sum_k\lambda_kw_k$, where the $\lambda_k$ are the eigenvalues of $X$ and $w_k=|U_{ik}|^2$ for a Haar unitary $U$ independent of $(\lambda_k)$. The vector $(w_k)$ is therefore uniformly distributed on the simplex and independent of $(\lambda_k)$. For the uniform distribution on the simplex in $\mathbb{R}^n$ we have $\mathbb{E}\prod_kw_k^{\alpha_k}=(n-1)!\prod_k\alpha_k!/(n-1+|\alpha|)!$, whence $\mathbb{E}[(\sum_k\lambda_kw_k)^m\,|\,\lambda]=m!\,(n-1)!\,h_m(\lambda)/(n+m-1)!$, where $h_m$ is the complete homogeneous symmetric polynomial. For $n=d_2$ and $\sum_k\lambda_k=0$ we obtain $h_1=0$, $h_2=\tfrac12\sum_k\lambda_k^2$ and $h_3=\tfrac13\sum_k\lambda_k^3$, which gives \eqref{eq:classmom}. The formula for $\mathbb{E}s_i^2$ then follows from \eqref{eq:mu2}.

(b) Write $w_k=E_k/\sum_lE_l$, where the $E_k$ are independent identically distributed exponential variables of unit mean. Then $\sqrt n\sum_k\lambda_kw_k=N_n/D_n$, with $N_n:=n^{-1/2}\sum_k\lambda_k(E_k-1)$ and $D_n:=n^{-1}\sum_lE_l\to1$ in probability. Conditionally on $\lambda$, $N_n$ is a sum of independent centred terms with total variance $\tr X^2$, and the Lyapunov ratio is $9\sum_k\lambda_k^4/(n\tr X^2)^2\le9\|X\|_{\rm op}^2/(n\tr X^2)$. Every subsequence has a further subsequence along which $d_1$ is constant or tends to infinity; since the limits do not depend on $d_1$, it suffices to treat these two cases. By Theorem~\ref{thm:edge} ($d_1\to\infty$) and Theorem~\ref{thm:smalld1}(c) ($d_1$ fixed), $\|X\|_{\rm op}\le4$ with probability tending to one. On this event $\tr X^2=\tr g(X)$ with $g(x)=\min(x^2,16)$, so that $\tr X^2\to1$ in probability by Theorem~\ref{thm:bulk}(b), since the limit law has unit variance and support contained in $[-4,4]$. Along any subsequence there is a further subsequence on which $\|X\|_{\rm op}\le4$ from some index on and $\tr X^2\to1$ almost surely. The Lyapunov theorem then applies conditionally on $\lambda$, and dominated convergence of characteristic functions gives $N_n\Rightarrow N(0,1)$ along this subsequence. The limit does not depend on the subsequence, so $N_n\Rightarrow N(0,1)$ along the whole sequence, and Slutsky's theorem gives the first assertion. For the second, $\mathbb{E}\|\mathrm{diag}\,S\|_1=d_2\mathbb{E}|S_{11}|=\mathbb{E}|\sqrt{d_2}X_{11}|/(d_1\sqrt{d_2})$. The bound $\mathbb{E}(\sqrt{d_2}X_{11})^2=d_2\mu_2/(d_2+1)\le1$ ensures uniform integrability, so $\mathbb{E}|\sqrt{d_2}X_{11}|\to\mathbb{E}|N(0,1)|=\sqrt{2/\pi}$.
\end{proof}

Statement (b) is componentwise: the $s_i$ are not independent, since $\sum_i s_i=0$. The two regimes of Corollary~\ref{cor:flat} both lead to a Gaussian law, although the asymmetry of the shifted Marchenko--Pastur law affects the skewness of $X_{ii}$ at order $d_2^{-1/2}$. By \eqref{eq:classmom}, this skewness equals $2\,\mathbb{E}\tr(X^3)\sqrt{d_2+1}/[(d_2+2)\mu_2^{3/2}]$. The third moment tends to $1/d_1$ at fixed $d_1$ and to zero when both dimensions grow, so that the skewness multiplied by $\sqrt{d_2}$ tends to $2/d_1$ and to zero, respectively.

\emph{Comparison with uniform stochastic matrices.} The Dirichlet structure of the columns is due to Ref.~\cite{4}; the variance formula and the Gaussian limit stated here are given in the explicit form needed for the comparison. As shown in Proposition~10 of Ref.~\cite{4}, in the ensemble obtained by superdecoherence each column of $T$ is distributed according to the Dirichlet law $\mathrm{Dir}(M,\dots,M)$ on $d_2$ components, and the columns are not independent. Indeed $V|j\rangle$ is uniform on the unit sphere of $\mathbb{C}^{d_2M}$, so $(|\langle i,m|V|j\rangle|^2)_{i,m}$ is uniform on the simplex, and summation over $m$ groups its components. By contrast, for the uniform measure on column-stochastic matrices the columns are independent and uniformly distributed on the simplex, $\mathrm{Dir}(1,\dots,1)$ \cite{41} (Remark~2 of Ref.~\cite{4}). For square matrices this is the transpose of the Dirichlet--Markov ensemble of row-stochastic matrices \cite{42}; see also the random Markov matrices analysed by Horvat \cite{43}. In this case $s_i^{\rm flat}$ is the mean of $d_1$ independent identically distributed $\mathrm{Beta}(1,d_2-1)$ variables, minus $1/d_2$, with $\Var s_i^{\rm flat}=(d_2-1)/[d_1d_2^2(d_2+1)]$. From Proposition~\ref{prop:classical}(a) with $M=d_1d_2$ we obtain
\begin{equation}
  \frac{\Var s_i^{\rm flat}}{\mathbb{E}s_i^2}=\frac{d_1^2d_2^4-1}{d_1(d_2+1)^2(d_2-1)}=d_1d_2\big(1+O(d_2^{-1})\big).
  \label{eq:ratio}
\end{equation}
Thus stochastic matrices obtained by superdecoherence of generic quantum operations are typically much closer to bistochasticity than those generated according to the uniform measure: the standard deviations of the deviations differ by a factor asymptotically equal to $\sqrt{d_1d_2}$. The two Gaussian approximations hold in different regimes. The skewness of $s_i^{\rm flat}$, equal to $2(d_2-2)\sqrt{d_2+1}/[(d_2+2)\sqrt{(d_2-1)d_1}]$, tends to $2/\sqrt{d_1}$ as $d_2\to\infty$. Hence the Gaussian law is obtained only if $d_1\to\infty$, whereas Proposition~\ref{prop:classical}(b) also applies at fixed $d_1$.

\begin{table}[t]
\caption{Trace norms for $d_1=d_2=d$, $M=d^2$, from $n_s$ channels sampled with QuantumInformation.jl \cite{44} (standard errors in parentheses, in units of the last digits). The limits are $8/(3\pi)=0.84883$ (Corollary~\ref{cor:tracenorm}) and $\sqrt{2/\pi}=0.79788$ (Proposition~\ref{prop:classical}(b)).}
\label{tab:trace}
\begin{ruledtabular}
\begin{tabular}{c r r r}
$d$ & $n_s$ & $d\,\|S\|_1$ & $d^{3/2}\|\mathrm{diag}\,S\|_1$ \\
\hline
8  & 800 & 0.8386 (28) & 0.7450 (74) \\
16 & 400 & 0.8453 (21) & 0.7662 (74) \\
24 & 200 & 0.8454 (17) & 0.7703 (89) \\
32 & 100 & 0.8474 (18) & 0.7803 (88) \\
\end{tabular}
\end{ruledtabular}
\end{table}

For $d_1=d_2=d$, Corollary~\ref{cor:tracenorm} and Proposition~\ref{prop:classical}(b) give $\|S\|_1\simeq8/(3\pi d)$ and $\mathbb{E}\|\mathrm{diag}\,S\|_1\simeq\sqrt{2/\pi}\,d^{-3/2}$, while the central limit theorem gives $\mathbb{E}\|s^{\rm flat}\|_1\simeq\sqrt{2/(\pi d)}$. Hence the diagonal deviation is smaller than $\|S\|_1$ by a factor of order $d^{1/2}$, and smaller than the deviation $\|s^{\rm flat}\|_1$ of the flat stochastic ensemble by a factor of order $d$. These results are illustrated by the data of Table~\ref{tab:trace}. The random channels were generated from random Choi matrices \cite{4} with QuantumInformation.jl \cite{44}, and the stochastic matrices were obtained from the diagonal elements of the Choi matrices. The estimated values of $\mathbb{E}s_i^2$ agree with the exact ones within statistical errors for $(d_1,d_2)=(3,6)$, $(4,8)$ and $(6,6)$, from samples of $4000$ channels each. For $(d_1,d_2)=(2,60)$, $(2,100)$ and $(3,60)$ the skewness of $X_{ii}$ agrees with the exact value given by \eqref{eq:classmom} within statistical errors. The standard errors take into account the uncertainty of the two moments, treating the channel as the sampling unit. The exact moments entering \eqref{eq:classmom} follow from \eqref{eq:EtrA_char}--\eqref{eq:J}.

\section{Conclusions}
\label{sec:conclusions}

In this work we studied the properties of generic quantum operations related to their non-unitality. We considered the difference $S$ between the image of the maximally mixed state and the maximally mixed state of the output space. By representing the rescaled shift as $X=\mathbb{E}[Z\,|\,V]$, the conditional expectation of a centred Wishart matrix, we determined the limiting empirical spectral distribution for a family of measures on the set of channels, without any condition on the ratio of the dimensions.

For the uniform measure the spectral density tends to the semicircle law when $d_1$ and $d_2$ are large. Its main corrections are described by two coefficients: one is determined by a shifted Marchenko--Pastur law at fixed input dimension, the other by the limit of the traceless GUE at fixed output dimension. By conditioning the remainder on the isometry, we wrote it as a sum of independent matrices and used the matrix Bernstein inequality to bound its norm. Combining pinching with the bound $\|R\|_{\rm op}=\OP(\sqrt{\log d_2}/d_2)$ for $d_1/\log d_2\to\infty$ yields the marginal Tracy--Widom laws at arbitrary ratios, at both edges if $d_1\ge2$ (Lemma~\ref{lem:Rop} and Theorems~\ref{thm:upper} and~\ref{thm:lower}). We also related $S$ to the deviation from bistochasticity of a random quantum operation subjected to superdecoherence. Its components are asymptotically Gaussian, and their typical size for the uniform measure on quantum operations is smaller, by a factor asymptotically equal to $\sqrt{d_1d_2}$, than that of random stochastic matrices drawn from the uniform measure.

For $d_1\ge2$ the two soft edges are asymptotically independent (Appendix~\ref{app:jointedges}). If $d_1/d_2^{2/3}\to c\in(0,\infty]$, the limiting distribution function of $d_2^{2/3}(\|X\|_{\rm op}-2)$ is $F_2(t-1/c)F_2(t+1/c)$ ($1/\infty=0$), hence $F_2(t)^2$ for a fixed positive ratio $d_1/d_2$. For $d_1=o(d_2^{2/3})$ the upper edge governs the norm. Two problems remain open. A direct combinatorial interpretation of the correction $j\Cat_j+\binom{2j}{2}\Cat_{j-1}$ in the Weingarten expansion would also be interesting. Finally, one may ask what the finite-size corrections and the edge fluctuations are for other measures on quantum channels.

\section*{Data availability}
The code and data that support the findings of this article are openly available on Zenodo~\cite{Zenodo}.

\begin{acknowledgments}
We thank Dariusz Chru\'sci\'nski, Sergey Denisov, Ryszard Kukulski and Wojciech Tarnowski for discussions on random channels, random generators and superdecoherence. The calculations used QuantumInformation.jl \cite{44} and IntegrateUnitary.jl \cite{45}. \L{}.~P. and Z.~P. acknowledge support from the National Science Centre (NCN), Poland, under project OPUS No.~2022/47/B/ST6/02380. K.~\.{Z}. acknowledges financial support from the European Union through the ERC Advanced Grant TAtypic, project No.~101142236.

The AI models Claude and GPT were used for numerical calculations, development of the explicit matrix formulas, literature searches, and manuscript editing. The authors directed the work, reviewed the resulting formulas and arguments, and take full responsibility for the results and their presentation.
\end{acknowledgments}

\appendix

\section{Proofs of Lemmas~\ref{lem:transfer}, \ref{lem:gauss} and~\ref{lem:Rop}}
\label{app:proofs}

\emph{Proof of Lemma~\ref{lem:transfer}.} Let $\|B\|_\alpha:=(\tr|B|^\alpha)^{1/\alpha}$ (a normalized Schatten norm, used only in this appendix). For $1/\alpha_1+1/\alpha_2+1/\alpha_3=1$, the Schatten--H\"older inequality \cite{19}, divided by $d_2$, gives $|\tr(B_1B_2B_3)|\le\prod_i\|B_i\|_{\alpha_i}$. Write $Z^k-X^k=\sum_{b=0}^{k-1}Z^bRX^a$ with $a=k-1-b$, and use the exponents $\alpha_1=(2k-2)/b$, $\alpha_2=2$, $\alpha_3=(2k-2)/a$ (or the two-factor version if $a$ or $b$ vanishes). Then
\begin{equation*}
  |\tr(Z^bRX^a)|\le(\tr Z^{2k-2})^{\frac{b}{2k-2}}\,(\tr R^2)^{\frac12}\,(\tr X^{2k-2})^{\frac{a}{2k-2}} .
\end{equation*}
Taking expectations, we use the scalar H\"older inequality with the same exponents and the bound $\mathbb{E}\tr X^{2k-2}\le\mathbb{E}\tr Z^{2k-2}$ (Lemma~\ref{lem:unifmom}). Each product is then bounded by $(\mathbb{E}\tr Z^{2k-2})^{1/2}(\mathbb{E}\tr R^2)^{1/2}$, since $(a+b)/(2k-2)=\tfrac12$. Summing over the $k$ products and applying Lemma~\ref{lem:unifmom} for $j=k-1$ together with \eqref{eq:trR2}, we obtain \eqref{eq:transfer}.

\emph{Proof of Lemma~\ref{lem:gauss}.} (i) On the event $\{H\succ0\}$ we have $\lambda_{\max}(H)^{-1}\Id\preceq H^{-1}\preceq\lambda_{\min}(H)^{-1}\Id$. Congruence by $G_i$, summation over $i$ and \eqref{eq:reduction} give \eqref{eq:sandwich}.

(ii) Lemma~7.2 of Ref.~\cite{34} is stated for the class $\mathrm{GRM}(m,n,1)$ of $m\times n$ matrices with independent entries of density $\pi^{-1}e^{-|z|^2}$, hence of unit variance, as here. Applied to $B=\Gamma^\dagger$ with $m=N$ and $n=r$, it gives $\mathbb{E}\,\Tr e^{t\Gamma\Gamma^\dagger}\le r\exp\big((\sqrt N+\sqrt r)^2t+(N+r)t^2\big)$ for $t\in[0,\tfrac12]$, and $\mathbb{E}\,\Tr e^{-t\Gamma\Gamma^\dagger}\le r\exp\big(-(\sqrt N-\sqrt r)^2t+(N+r)t^2\big)$ for $t\ge0$. The second bound uses $m\ge n$, that is $r\le N$. Since $e^{\pm ts_\bullet^2}\le\Tr e^{\pm t\Gamma\Gamma^\dagger}$, Jensen's inequality applied with $t=\sqrt{\log r/(N+r)}$, which is at most $\tfrac12$ because $4\log r\le 2r\le N+r$, gives
\begin{multline*}
  \mathbb{E}s_{\max}^2\le(\sqrt N+\sqrt r)^2+2\sqrt{(N+r)\log r}, \\
  \mathbb{E}s_{\min}^2\ge(\sqrt N-\sqrt r)^2-2\sqrt{(N+r)\log r}.
\end{multline*}
Equation \eqref{eq:gordonmax} follows from $\sqrt{N+r}\le\sqrt N+\sqrt r$. The singular values are $1$-Lipschitz functions for the Frobenius norm, and the real coordinates of $\Gamma$ are independent $\mathcal N(0,\tfrac12)$ variables, so the Gaussian concentration inequality gives the tail bound and $\Var(s_{\min})\le2$. Hence $(\mathbb{E}s_{\min})^2\ge a^2-y$ with $a=\sqrt N-\sqrt r$ and $y=2\sqrt{(N+r)\log r}+2$. Under the hypotheses of the lemma, $a\ge\sqrt N/2$ and $y\le a^2$, so that $\mathbb{E}s_{\min}\ge a-y/a\ge\sqrt N-\sqrt r-2\sqrt{5\log r}-4/\sqrt N$, which implies \eqref{eq:gordon}.

(iii) Apply (ii) to $\widehat W$ ($r=d_2$, $N=p=d_1^2d_2$, which satisfies the hypotheses for $d_1\ge2$ and $d_2$ large) with $t=\sqrt{2\log d_2}$. With probability at least $1-4d_2^{-2}$ we have $\sqrt p-\sqrt{d_2}-t_2\le s_{\min}(\widehat W)\le s_{\max}(\widehat W)\le\sqrt p+\sqrt{d_2}+t_2$, where $t_2:=t+5\sqrt{\log d_2}+1$. Since $Z=(\widehat W\widehat W^\dagger-p\Id)/\sqrt{d_2p}$ and $\sqrt{d_2/p}=1/d_1$,
\begin{equation*}
  \frac{\big(\sqrt p\pm(\sqrt{d_2}+t_2)\big)^2-p}{\sqrt{d_2p}}
  =\pm2\pm\frac{2t_2}{\sqrt{d_2}}+\frac{(1+t_2/\sqrt{d_2})^2}{d_1}.
\end{equation*}
For $t_2=O(\sqrt{\log d_2})$ this gives \eqref{eq:Zedge}, uniformly in $d_1$.

\emph{Proof of Lemma~\ref{lem:Rop}.} Write $n=d_2$ and $D=d_1n^2$. In this proof $n$ denotes $d_2$, not the index of the sequence. Let $\mathcal{T}(\rho):=\sum_{i=1}^MV_i\rho V_i^\dagger$ be the completely positive map $\M_{d_1}(\mathbb{C})\to\M_n(\mathbb{C})$, let $A_0:=\mathcal{T}(\Id_{d_1})=d_1A$, and let $\Xi_{ij}:=\Tr(V_i^\dagger V_j)$, which forms a positive semidefinite $M\times M$ matrix.

\emph{Representation.} Since $G_i=V_iH^{1/2}$, we have $\ppr\ppr^\dagger=\sum_iG_iG_i^\dagger=\mathcal{T}(H)$, and \eqref{eq:Z} gives
\begin{equation}
  R=Z-X=\frac{\mathcal{T}(H)-D\,A_0}{d_1n}.
  \label{eq:Rrep}
\end{equation}
By Lemma~\ref{lem:decouple}(i), $H$ is independent of $V$ and distributed as $\sum_{a=1}^{D}g_ag_a^\dagger$, where the $g_a$ are independent standard complex Gaussian vectors in $\mathbb{C}^{d_1}$ with $\mathbb{E}\,g_ag_a^\dagger=\Id_{d_1}$. Hence $(V,R)$ has the same law as $(V,(d_1n)^{-1}\sum_{a=1}^DY_a)$ with $Y_a:=\mathcal{T}(g_ag_a^\dagger)-A_0$, where, conditionally on $V$, the matrices $Y_a$ are independent, Hermitian and centred.

\emph{Conditional variance.} For $\Omega\in\M_{d_1}(\mathbb{C})$ Wick's formula gives $\mathbb{E}[gg^\dagger\Omega gg^\dagger]=\Omega+\Tr(\Omega)\Id$. Hence
\begin{equation*}
  \mathbb{E}[\mathcal{T}(gg^\dagger)^2\,|\,V]
  =\sum_{i,j}V_i\big(V_i^\dagger V_j+\Xi_{ij}\Id\big)V_j^\dagger=A_0^2+Q
\end{equation*}
with $Q:=\sum_{i,j}\Xi_{ij}V_iV_j^\dagger$, so that $\mathbb{E}[Y_a^2\,|\,V]=Q$. With $B(V)=(V_1\cdots V_M)$, as in the proof of Theorem~\ref{thm:edge}, we obtain $Q=B(V)(\Xi\otimes\Id_{d_1})B(V)^\dagger\preceq\|\Xi\|_{\rm op}B(V)B(V)^\dagger=\|\Xi\|_{\rm op}A_0$, and therefore
\begin{equation}
  \Big\|\sum_{a=1}^{D}\mathbb{E}\Big[\Big(\frac{Y_a}{d_1n}\Big)^2\,\Big|\,V\Big]\Big\|_{\rm op}
  =\frac{\|Q\|_{\rm op}}{d_1}\le\frac{\|\Xi\|_{\rm op}\,\|A_0\|_{\rm op}}{d_1}.
  \label{eq:varpar}
\end{equation}

\emph{The good event.} Since $A_0=(X+d_1\Id)/n$, Theorem~\ref{thm:edge} implies that $\|A_0\|_{\rm op}\le4d_1/n$ with probability tending to one. Furthermore $\Xi_{ij}=\Tr(G_i^\dagger G_jH^{-1})=\sum_{r,a,b}\overline{(G_i)_{ra}}\,(H^{-1})_{ba}\,(G_j)_{rb}$, so that $\Xi=\Gamma K\Gamma^\dagger$ with $K:=\Id_n\otimes(H^{-1})^{T}\succeq0$, $\|K\|_{\rm op}=\lambda_{\min}(H)^{-1}$, and $\Gamma$ denoting the $M\times nd_1$ matrix with entries $\Gamma_{i,(r,a)}=\overline{(G_i)_{ra}}$. Since $nd_1=M$, the latter is a square complex Ginibre matrix. Thus $\|\Xi\|_{\rm op}\le\|\Gamma\|_{\rm op}^2/\lambda_{\min}(H)$. By Lemma~\ref{lem:gauss}(ii), with deviation $\sqrt{\log n}$ applied to the $M\times M$ matrix $\Gamma$ and to the $d_1\times D$ matrix $W^\dagger$, we have $\|\Gamma\|_{\rm op}^2\le5M$ and $\lambda_{\min}(H)=s_{\min}(W^\dagger)^2\ge D/2$ with probability tending to one, so that $\|\Xi\|_{\rm op}\le10M/D=10/n$. Let $\mathcal{E}$ be the event, measurable with respect to $V$, $\{\|A_0\|_{\rm op}\le4d_1/n,\ \|\Xi\|_{\rm op}\le10/n\}$. Then $\mathbb{P}(\mathcal{E})\to1$, and on $\mathcal{E}$ the left-hand side of \eqref{eq:varpar} is at most $40/n^2$. Neither bound requires a restriction on the ratio $d_1/n$.

\emph{Truncation.} We truncate each summand in operator norm. Write $g_a=\sqrt{s_a}\,u_a$, where $s_a:=\|g_a\|^2$ follows the Gamma law with shape parameter $d_1$ and unit scale, and $u_a$ is independent of $s_a$ and uniform on the unit sphere of $\mathbb{C}^{d_1}$. Since $V$ is Haar distributed and independent of $g_a$, the vector $Vu_a$ is, unconditionally, a Haar unit vector in $\mathbb{C}^{nM}$. Consequently
\begin{equation*}
  \mathcal{T}(g_ag_a^\dagger)\ \overset{\rm law}{=}\ s_a\,\frac{GG^\dagger}{\Tr(GG^\dagger)},
\end{equation*}
where $G$ is an $n\times M$ complex Ginibre matrix independent of $s_a$. The Gamma tail bounds, and Lemma~\ref{lem:gauss}(ii) applied to $G$ with deviation $\sqrt M$, show that $s_a\le2d_1$, $\|G\|_{\rm op}\le4\sqrt M$ and $\Tr(GG^\dagger)\ge nM/2$, except on an event of probability at most $C_0e^{-c_0d_1}$, with absolute constants $c_0,C_0>0$; here we used $M=d_1n\ge d_1$. Hence the events $F_a:=\{\|\mathcal{T}(g_ag_a^\dagger)\|_{\rm op}\le64d_1/n\}$ satisfy $\mathbb{P}(\bigcup_aF_a^c)\le C_0De^{-c_0d_1}\to0$, since $d_1/\log n\to\infty$. This estimate is unconditional, whereas the truncation below is performed conditionally on $V$. Let $\widetilde Y_a:=Y_a\mathbf{1}_{F_a}-\mathbb{E}[Y_a\mathbf{1}_{F_a}|V]$. Then $\mathbb{E}[\widetilde Y_a^2|V]\preceq\mathbb{E}[Y_a^2\mathbf{1}_{F_a}|V]\preceq Q$. On $F_a\cap\mathcal{E}$ we have $\|Y_a\|_{\rm op}\le68d_1/n$, so that on $\mathcal{E}$ we obtain $\|\widetilde Y_a\|_{\rm op}/(d_1n)\le L/n^2$ with $L:=136$.

\emph{Bernstein inequality.} Conditionally on $V\in\mathcal{E}$, the matrices $\widetilde Y_a/(d_1n)$ are independent, centred and Hermitian, with norm at most $L/n^2$ and variance parameter at most $40/n^2$. The matrix Bernstein inequality \cite{35} (Theorem 1.4), applied to the matrices $\pm\widetilde Y_a/(d_1n)$ of size $n$, gives, for $t>0$,
\begin{multline*}
  \mathbb{P}\Big(\Big\|\sum_a\frac{\widetilde Y_a}{d_1n}\Big\|_{\rm op}\ge t\,\Big|\,V\Big)\\
  \le2n\exp\Big(-\frac{t^2/2}{40/n^2+Lt/(3n^2)}\Big).
\end{multline*}
For $t=b_0\sqrt{\log n}/n$ the exponent equals $b_0^2\log n/(80+2Lb_0\sqrt{\log n}/(3n))$, which is at least $b_0^2\log n/81$ for all large $n$. The bound is therefore at most $2n^{1-b_0^2/81}$, which tends to zero for $b_0>9$.

\emph{Conclusion.} On $\bigcap_aF_a$ we can write $R=(d_1n)^{-1}\sum_a\widetilde Y_a+(d_1n)^{-1}\sum_a\mathbb{E}[Y_a\mathbf{1}_{F_a}|V]$. Since $\mathbb{E}[Y_a|V]=0$ and the $g_a$ are identically distributed, the second term equals $-n\,\beta(V)$, where $\beta(V):=\mathbb{E}[Y_1\mathbf{1}_{F_1^c}|V]$ and we used $D/(d_1n)=n$. Trace preservation and positivity give $\|\mathcal{T}(g_ag_a^\dagger)\|_{\rm op}\le\Tr\mathcal{T}(g_ag_a^\dagger)=s_a$ and $\|A_0\|_{\rm op}\le\Tr A_0=d_1$, so that $\|Y_a\|_{\rm op}\le s_a+d_1$. The Cauchy--Schwarz inequality then gives $\mathbb{E}\|\beta(V)\|_{\rm op}\le(\mathbb{E}(s_1+d_1)^2)^{1/2}\,\mathbb{P}(F_1^c)^{1/2}\le3d_1\sqrt{C_0}\,e^{-c_0d_1/2}$. By Markov's inequality, $n\|\beta(V)\|_{\rm op}=\OP(nd_1e^{-c_0d_1/2})=\oP(n^{-1})$, since $d_1/\log n\to\infty$. Thus, for all large $n$,
\begin{multline*}
  \mathbb{P}\big(\|R\|_{\rm op}>2b_0\sqrt{\log n}/n\big)\le\mathbb{P}(\mathcal{E}^c)+\mathbb{P}\Big(\bigcup_aF_a^c\Big)\\
  +2n^{1-b_0^2/81}+\mathbb{P}\big(n\|\beta(V)\|_{\rm op}>b_0\sqrt{\log n}/n\big),
\end{multline*}
and each term tends to zero. This is \eqref{eq:Roplog}.

\section{Exact finite-size corrections}
\label{app:corrections}

Having established the semicircle law for the uniform ensemble, we now look for the finite-size corrections to the moments. We show that the leading contributions due to the sizes of the input and output spaces can be computed independently.

\begin{proposition}[Joint analyticity of the moments]
\label{prop:structure}
Fix $j\ge1$ and $M=d_1d_2$. In the variables $x=1/d_1$, $y=1/d_2$, $\mu_{2j}$ coincides, for every admissible pair with $d_1d_2^2\ge2j$, with a rational function $\mu_{2j}(x,y)$ that is holomorphic on
\begin{equation}
  \mathcal{D}_j:=\big\{(x,y)\in\mathbb{C}^{2}:\;|x|<2,\;|y|<\tfrac{1}{2\sqrt{j}}\big\},
  \label{eq:polydisc}
\end{equation}
and whose Taylor series contains only the monomials $x^{2a}y^{2b}$, $a,b\ge0$:
\begin{equation}
  \mu_{2j}(x,y)=\sum_{a,b\ge0}t_{ab}\,x^{2a}y^{2b}.
  \label{eq:taylor}
\end{equation}
The input axis is $\mu_{2j}(x,0)=m_{2j}(1/x)$, so $t_{00}=\Cat_j$ and $t_{10}=Q_j$ of \eqref{eq:Q}. Put $P_j:=-t_{01}$. There is a constant $C_j$ such that
\begin{equation}
  \Big|\mu_{2j}-\Cat_j+\frac{P_j}{d_2^{2}}-\frac{Q_j}{d_1^{2}}\Big|
  \le C_j\Big(\frac{1}{d_1^{2}}+\frac{1}{d_2^{2}}\Big)^{2}
  \label{eq:split}
\end{equation}
for every pair with $d_1\ge2$ and $d_2\ge8\sqrt j$. In particular, along $d_1=\alpha d_2$ no power of $\alpha$ other than $\alpha^0$ and $\alpha^{-2}$ occurs at order $d_2^{-2}$.
\end{proposition}

\begin{proof}
\emph{Step 0: exact rewrite.} Let $k=2j$ and $D=d_1d_2^2=1/(xy^2)$. Put $\widehat C_\lambda(t):=\prod_{w\in\mathcal{C}(\lambda)}(1+wt)$, so that $C_\lambda(d_1)=x^{-k}\widehat C_\lambda(x)$ and $C_\lambda(D)=(xy^2)^{-k}\widehat C_\lambda(xy^2)$. Using $c(\cdot)=k-|\cdot|$ in \eqref{eq:EtrA_char}--\eqref{eq:J}, the moment $N_k:=(d_1d_2)^k\,\mathbb{E}\Tr(A^k)/d_2$ is given, for $d_1d_2^2\ge k$, by
\begin{equation}
  \begin{split}
    N_k=\frac{1}{k!}\sum_{\lambda\vdash k}&f^\lambda\,
      \frac{\widehat C_\lambda(x)}{\widehat C_\lambda(xy^2)}\\
      &\times\sum_{\sigma\in S_k}\chi^\lambda(\sigma)\,x^{-c(\sigma)}\,
      y^{\,|\sigma|+|\gamma\sigma|-(k-1)} ,
  \end{split}
  \label{eq:step0}
\end{equation}
and $N_0=1$. The exponent of $y$ is nonnegative, since $|\sigma|+|\gamma\sigma|\ge|\gamma|=k-1$, and it is even, since $\sgn(\sigma)\sgn(\gamma\sigma)=(-1)^{k-1}$. Every factor $\widehat C_\lambda(xy^2)$ occurring in $N_0,\dots,N_k$ divides $\mathcal{Q}(x,y):=\prod_{w=-(k-1)}^{k-1}(1+w\,xy^{2})^{k}$, and $\mathcal{Q}(0,y)=\mathcal{Q}(x,0)=1$. Inserting \eqref{eq:step0} into
\begin{equation}
  \mu_{2j}=\sum_{i=0}^{2j}\binom{2j}{i}(-1)^{i}\,x^{-(2j-i)}\,N_i
  \label{eq:centering}
\end{equation}
we obtain
\begin{equation}
  \mu_{2j}=\frac{\mathcal{N}(x,y)}{\mathcal{Q}(x,y)},\qquad
  \mathcal{N}(x,y)=\sum_{m\ge L}a_m(y)\,x^{m},
  \label{eq:NoverQ}
\end{equation}
which is a finite sum of polynomials $a_m$ in $y^2$, with $a_L\not\equiv0$ and, a priori, $L\in\mathbb{Z}$.

\emph{Step 1: $L\ge0$.} Suppose that $L<0$. Fix an integer $s\ge2$ and let $d_1\to\infty$ with $d_2=s$ fixed. Then $\mathcal{Q}(x,1/s)\to1$ and $x^{-L}\mu_{2j}(x,1/s)\to a_L(1/s)$. By Lemma~\ref{lem:unifmom}, $\mu_{2j}\in[0,\Der_{2j}]$ for every admissible pair, so $a_L(1/s)=0$. Since this holds for all $s\ge2$, we get $a_L\equiv0$, a contradiction. Hence $\mathcal{N}$ is a polynomial, even in $y$. On $\mathcal{D}_j$ we have $|w\,xy^2|<(2j-1)/(2j)<1$ for every content $w$, so $\mathcal{Q}\ne0$ and $\mu_{2j}$ is holomorphic.

\emph{Step 2: parity in $x$.} For the conjugate diagram $\lambda'$ we have $f^{\lambda'}=f^\lambda$, $\chi^{\lambda'}=\sgn\cdot\chi^\lambda$ and $\widehat C_\lambda(-t)=\widehat C_{\lambda'}(t)$. Together with $(-x)^{-c(\sigma)}=(-1)^k\sgn(\sigma)x^{-c(\sigma)}$, this shows that the $\lambda$ term of $N_k(-x,y)$ equals $(-1)^k$ times the $\lambda'$ term of $N_k(x,y)$. Hence $N_k(-x,y)=(-1)^kN_k(x,y)$, and \eqref{eq:centering} gives $\mu_{2j}(-x,y)=\mu_{2j}(x,y)$.

\emph{Step 3: the input axis.} Since $\mathcal{Q}(x,0)=1$, the function $\mu_{2j}(x,0)$ is a polynomial and, for fixed $d_1\ge2$, $\mu_{2j}(1/d_1,0)=\lim_{d_2\to\infty}\mu_{2j}(1/d_1,1/d_2)=m_{2j}(d_1)$ by Corollary~\ref{cor:flat}(ii). Two polynomials that agree at $x=1/d_1$ for $d_1=2,3,\dots$ are identical.

\emph{Step 4: the remainder.} For the closed polydisc we have $\{|x|\le1\}\times\{|y|\le(4\sqrt j)^{-1}\}\subset\mathcal{D}_j$, so that $|\mu_{2j}|\le B_j$ there and $|t_{ab}|\le B_j(4\sqrt j)^{2b}$. On $K_j:=\{|x|\le\tfrac12\}\times\{|y|\le(8\sqrt j)^{-1}\}$ we put $u=|x|^2$ and $v=16j|y|^2$, both at most $\tfrac14$. Then
\begin{multline*}
  \sum_{a+b\ge2}|t_{ab}||x|^{2a}|y|^{2b}\le B_j\sum_{n\ge2}(u+v)^n\le 2B_j(u+v)^2 \\
  \le 2B_j(16j)^2(|x|^2+|y|^2)^2 .
\end{multline*}
Every pair with $d_1\ge2$, $d_2\ge8\sqrt j$ belongs to $K_j$, and we may take $C_j:=512\,j^2B_j$. The constant $C_j$ is not explicit, since $B_j$ is defined as a maximum.
\end{proof}

The remainder in \eqref{eq:split} is not uniformly $o(d_2^{-2})$ with respect to the ratio $d_1/d_2$. For $j\ge3$ the coefficient $t_{20}$ given by \eqref{eq:Q} does not vanish, so the term $t_{20}/d_1^4$ dominates $d_2^{-2}$ when $d_1^4/d_2^2\to0$. By the Taylor structure \eqref{eq:taylor}, the next order consists of exactly three terms, $t_{02}d_2^{-4}+t_{11}d_1^{-2}d_2^{-2}+t_{20}d_1^{-4}$. For $j=1$ only $t_{02}$ is nonzero, while for $j=2$ we have $t_{20}=0$.

The output coefficient is obtained from the opposite limit, $d_1\to\infty$ at fixed $d_2$. Let $\mathcal{G}$ be a $d_2\times d_2$ GUE matrix with $\mathbb{E}\,\mathcal{G}_{ab}\mathcal{G}_{cd}=d_2^{-1}\delta_{ad}\delta_{bc}$, and let $\mathcal{G}^{0}:=\mathcal{G}-\tr(\mathcal{G})\Id$ be its traceless part.

\begin{proposition}[Fixed output dimension]
\label{prop:fixedd2}
Fix $d_2\ge2$ and $M=d_1d_2$. As $d_1\to\infty$, $X\Rightarrow\sqrt{1-d_2^{-2}}\,\mathcal{G}^{0}$, with convergence of all mixed moments of the entries of the matrix. In particular
\begin{equation}
  \lim_{d_1\to\infty}\mu_{2j}
   =\big(1-d_2^{-2}\big)^{j}\,
    \mathbb{E}\,\tr\big[(\mathcal{G}^{0})^{2j}\big].
  \label{eq:fixedd2mom}
\end{equation}
\end{proposition}

\begin{proof}
Let $D=d_1d_2^2$ and $\Pi:=VV^\dagger=U\Pi_0U^\dagger$, where $U$ is Haar distributed on $U(D)$ and $\Pi_0$ is a fixed projector of rank $d_1$. Put $\Delta:=\Pi_0-d_2^{-2}\Id_D$, which is traceless and satisfies $\Tr\Delta^2=d_1(1-d_2^{-2})$. For a Hermitian matrix $B$ with $\Tr B=0$ we write $B_D:=B\otimes\Id_M$. Since $\Tr A=1$, the matrix $X$ is traceless, and
\begin{equation}
  \Tr(BX)=\frac{\sqrt{d_1d_2M}}{d_1}\Tr(B_D\Pi)=d_2\,\Tr\big(B_D\,U\Delta U^\dagger\big).
  \label{eq:Breduce}
\end{equation}
Applying \eqref{eq:wg} we get
\begin{equation}
  \begin{split}
   &\mathbb{E}\big[\Tr(B_DU\Delta U^\dagger)\big]^{k}\\
   &\quad=\sum_{\sigma,\tau\in S_k}\Wg_D(\sigma\tau^{-1})
     \prod_{c\subset\sigma}\Tr B_D^{\,|c|}
     \prod_{c'\subset\tau}\Tr\Delta^{|c'|}.
  \end{split}
  \label{eq:wgonepoint}
\end{equation}
Both matrices are traceless, so only fixed-point-free permutations $\sigma,\tau$ contribute, and $c(\sigma),c(\tau)\le k/2$. At fixed $d_2$ we have $\Tr B_D^a=O(D)$ and $\Tr\Delta^a=O(D)$ for each $a\ge2$, while $\Wg_D(\pi)=D^{-(k+|\pi|)}(\mathrm{wg}_0(\pi)+O(D^{-2}))$ with $\mathrm{wg}_0(\mathrm{id})=1$ \cite{13}. The $(\sigma,\tau)$ term is therefore of order $O(D^{c(\sigma)+c(\tau)+c(\sigma\tau^{-1})-2k})$. The exponent is $\le0$, with equality only for even $k$ and $\sigma=\tau$ a pairing. The $(k-1)!!$ surviving terms give $\mathbb{E}[\Tr(BX)]^k\to(k-1)!!\,\varsigma^k$ (and $0$ for odd $k$), where
\begin{equation*}
  \varsigma^2=\frac{d_2^2\,\Tr B_D^2\,\Tr\Delta^2}{D^2}
  =\big(1-d_2^{-2}\big)\frac{\Tr B^2}{d_2}.
\end{equation*}
By polarization in $B$ we obtain the convergence of all mixed moments of the coordinates of $X$, expressed in a basis of traceless Hermitian matrices, to those of a Gaussian vector. Since $\mathbb{E}[\Tr(B\mathcal{G}^0)]^2=\Tr B^2/d_2$ for traceless $B$, this limiting vector is distributed as $\sqrt{1-d_2^{-2}}\,\mathcal{G}^0$. Gaussian laws are determined by their moments, and $\tr(X^{2j})$ is a polynomial in the coordinates, so the proposition follows.
\end{proof}

\begin{theorem}[Output coefficient]
\label{thm:P}
For every $j\ge1$,
\begin{equation}
  P_j=j\,\Cat_j+\binom{2j}{2}\Cat_{j-1}-h_j,\qquad
  h_j:=\frac{j(j-1)}{12}\binom{2j}{j},
  \label{eq:Pthree}
\end{equation}
where $h_j$ are the Harer--Zagier numbers of genus one. Equivalently,
\begin{equation}
  P_j=-\,\frac{j\,(j^{2}-6j-19)}{12\,(j+1)}\binom{2j}{j}.
  \label{eq:P}
\end{equation}
\end{theorem}

\begin{proof}
\emph{GUE input.} Let $h_g(j)$ denote the number of pairings of $[2j]$ of genus $g$, so that $\mathbb{E}\,\tr(\mathcal{G}^{2j})=\sum_g h_g(j)\,d_2^{-2g}$. The Harer--Zagier recursion \cite{24,25}
\begin{equation}
  \begin{split}
    (j+1)h_g(j)=\;&2(2j-1)\,h_g(j-1)\\
     &+(j-1)(2j-1)(2j-3)\,h_{g-1}(j-2),
  \end{split}
  \label{eq:hz}
\end{equation}
with $h_0(0)=1$, gives $h_0(j)=\Cat_j$. For $g=1$ the identity $\binom{2j}{j}=\tfrac{2(2j-1)}{j}\binom{2j-2}{j-1}$ transforms the right-hand side, evaluated at $h_1(j-1)=\tfrac1{12}(j-1)(j-2)\binom{2j-2}{j-1}$ and $h_0(j-2)=\Cat_{j-2}$, into $\tfrac1{12}j(j-1)(j+1)\binom{2j}{j}$. Thus $h_1(j)=h_j$ by induction from $h_1(0)=h_1(1)=0$.

\emph{Scalar part.} The trace $\zeta:=\tr\mathcal{G}$ is a centred Gaussian variable with $\mathbb{E}\zeta^2=d_2^{-2}$ and $\mathbb{E}[\zeta\,\mathcal{G}^0_{ab}]=0$. Hence it is independent of $\mathcal{G}^0$, and
\begin{equation}
  \mathbb{E}\,\tr(\mathcal{G}^{2j})
  =\sum_{m\ge0}\binom{2j}{2m}\frac{(2m-1)!!}{d_2^{2m}}\,
    \mathbb{E}\,\tr\big[(\mathcal{G}^{0})^{2j-2m}\big].
  \label{eq:scalarsplit}
\end{equation}
Inverting this triangular system shows that $\mathbb{E}\,\tr[(\mathcal{G}^0)^{2j}]$ is a polynomial in $d_2^{-2}$, equal to $\Cat_j+\big(h_j-\binom{2j}{2}\Cat_{j-1}\big)d_2^{-2}+O(d_2^{-4})$. Hence
\begin{equation}
  \Lambda_j(y):=(1-y^2)^j\,\mathbb{E}\,\tr\big[(\mathcal{G}^0)^{2j}\big]\big|_{d_2=1/y}
  \label{eq:Lambdaj}
\end{equation}
is a polynomial in $y^2$ with $[y^2]\Lambda_j=h_j-\binom{2j}{2}\Cat_{j-1}-j\Cat_j$.

\emph{Identification.} By Step~1 of the proof of Proposition~\ref{prop:structure}, $\mu_{2j}(0,y)=\mathcal{N}(0,y)$ is a polynomial in $y^2$. Since $\mathcal{Q}(0,y)=1$, its value at $y=1/d_2$ equals $\lim_{d_1\to\infty}\mu_{2j}$ for every integer $d_2\ge2$. By Proposition~\ref{prop:fixedd2} this limit is $\Lambda_j(1/d_2)$. Two polynomials that coincide at infinitely many points are identical, so $-P_j=[y^2]\Lambda_j$, which gives \eqref{eq:Pthree}. Finally, the relations $\binom{2j}{2}\Cat_{j-1}=\tfrac j2\binom{2j}{j}$, $j\Cat_j=\tfrac{j}{j+1}\binom{2j}{j}$ and $12+6(j+1)-(j^2-1)=-(j^2-6j-19)$ give \eqref{eq:P}.
\end{proof}

\begin{table}[t]
\caption{Coefficients of Eq.~\eqref{eq:split} and the diagonal coefficient $a_j=P_j-Q_j$ for equal dimensions, with $\mu_{2j}|_{d_1=d_2=d}=\Cat_j-a_j/d^2+O(d^{-4})$. The entries agree with the closed forms \eqref{eq:Q}, \eqref{eq:P} and with an independent exact rational evaluation of \eqref{eq:EtrA_char}--\eqref{eq:J} (Appendix~\ref{app:methods}).}
\label{tab:PQ}
\begin{ruledtabular}
\begin{tabular}{c r r r}
$j$ & $P_j$ & $Q_j$ & $a_j$ \\
\hline
$1$ & $2$ & $0$ & $2$ \\
$2$ & $9$ & $1$ & $8$ \\
$3$ & $35$ & $9$ & $26$ \\
$4$ & $126$ & $56$ & $70$ \\
$5$ & $420$ & $300$ & $120$ \\
$6$ & $1254$ & $1485$ & $-231$ \\
$7$ & $3003$ & $7007$ & $-4004$ \\
$8$ & $2860$ & $32032$ & $-29172$ \\
\end{tabular}
\end{ruledtabular}
\end{table}

The values of $P_j$ and $Q_j$ obtained in this way are collected in Table~\ref{tab:PQ}. The finite-$d_1$ correction is positive for $j\ge2$, while the finite-$d_2$ correction is negative for $j\le8$ and positive for $j\ge9$. Indeed $j^2-6j-19$ changes sign at $j=3+2\sqrt7\simeq8.29$. For $d_1=d_2=d$ the two corrections give
\begin{equation}
  a_j=P_j-Q_j=-\frac{j\,(j^{2}+j-38)}{12\,(j+2)}\binom{2j}{j}.
  \label{eq:a}
\end{equation}
Thus, for $d_1=d_2=d$, the moments of the rescaled shift approach the Catalan numbers from below for $j\le5$ and from above for $j\ge6$. The GUE behaves differently: its moments, $\Cat_j+h_j/d^2+O(d^{-4})$, approach their limits from above for all $j\ge2$. Although both ensembles give the same limiting spectral density, their finite-size corrections are quite different. Table~\ref{tab:square} illustrates this effect with values computed from \eqref{eq:EtrA_char} and \eqref{eq:J}. For example, for $j=6$ the difference remains positive at $d=8$ and changes sign between $d=9$ and $d=10$ (the exact values are $19.313\ldots$ at $d=9$ and $-26.288\ldots$ at $d=10$).

To explain the origin of the corrections: by Corollary~\ref{cor:flat}, $Q_j$ is of genus zero. It counts the non-crossing partitions made of pairs together with either one block of size four or two blocks of size three. To interpret the output correction, compare $X$ with the Wishart matrix $Z$. Setting $\theta=x^2$ in \eqref{eq:wish}, we see that $\mathbb{E}\,\tr(Z^{2j})$ is a polynomial in $x^2$ and $y^2$; for instance $\mathbb{E}\,\tr(Z^4)=2+x^2+y^2+5x^2y^2$. The coefficient of the pure output monomial $x^0y^2$ is the number $h_j$ of genus-one pairings. Thus, in the convention of \eqref{eq:split}, $Z$ has output coefficient $-h_j$, while $X=\mathbb{E}[Z|V]$ has $P_j$. The difference $P_j+h_j=j\Cat_j+\binom{2j}{2}\Cat_{j-1}$, which equals $2,10,45,196$ for $j=1,\dots,4$, represents the contribution of order $d_2^{-2}$ of the normalization remainder $R$. In the proof of Theorem~\ref{thm:P} it appears through the variance deficit $(1-d_2^{-2})^j$ together with the removal of the scalar trace. For $j=1$ it equals $\mathbb{E}\,\tr(R^2)=2d_2^{-2}+O(d_2^{-4})$.

\begin{table}[t]
\caption{Exact values of $d^2(\Cat_j-\mu_{2j})$ on the square uniform ray $d_1=d_2=d$, $M=d^2$, obtained in rational arithmetic from \eqref{eq:EtrA_char}--\eqref{eq:J} and rounded to three decimals. The last column is the limit $a_j$ of Eq.~\eqref{eq:a}.}
\label{tab:square}
\footnotesize
\begin{ruledtabular}
\begin{tabular}{c r r r r r}
$j$ & $d=8$ & $d=16$ & $d=32$ & $d=64$ & $a_j$ \\
\hline
$1$ & $1.984$ & $1.996$ & $1.999$ & $2.000$ & $2$ \\
$2$ & $8.063$ & $8.021$ & $8.006$ & $8.001$ & $8$ \\
$3$ & $27.142$ & $26.346$ & $26.090$ & $26.023$ & $26$ \\
$4$ & $79.278$ & $72.709$ & $70.703$ & $70.177$ & $70$ \\
$5$ & $178.421$ & $136.329$ & $124.193$ & $121.055$ & $120$ \\
$6$ & $81.247$ & $-149.257$ & $-210.379$ & $-225.834$ & $-231$ \\
$7$ & $-2583.290$ & $-3671.914$ & $-3923.082$ & $-3983.912$ & $-4004$ \\
$8$ & $-24120.661$ & $-28286.723$ & $-28979.299$ & $-29125.688$ & $-29172$ \\
\end{tabular}
\end{ruledtabular}
\end{table}

\section{Computational methods}
\label{app:methods}

To evaluate the moments we expand the sum \eqref{eq:J} using $x^{c(\pi)}=\sum_{\nu\vdash k}\frac{f^\nu C_\nu(x)}{k!}\chi^\nu(\pi)$ for $x=d_2$, together with $\chi^\lambda*\chi^\nu=\delta_{\lambda\nu}\frac{k!}{f^\lambda}\chi^\lambda$. We obtain
\begin{equation}
  J_\lambda=\frac{1}{k!}\sum_{\nu\vdash k}\chi^\nu(\gamma)\,C_\nu(d_2)
  \sum_{\xi\vdash k}\frac{k!}{z_\xi}\,\chi^\lambda(\xi)\chi^\nu(\xi)\,M^{\ell(\xi)},
  \label{eq:J2}
\end{equation}
where $k!/z_\xi$ is the size of the conjugacy class of cycle type $\xi$, and $z_\xi=\prod_i i^{m_i}m_i!$ for a partition $\xi$ with $m_i$ parts equal to $i$. Since $\chi^\nu(\gamma)=(-1)^s$ for the hook diagrams $\nu=(k-s,1^s)$ and vanishes otherwise, only $k$ hooks contribute. Thus, for given characters, instead of summing over $(k!)^2$ terms as in \eqref{eq:EtrA}, we sum over a number of terms equal to $k$ times the square of the number of partitions of $k$.

To check the results, we evaluated \eqref{eq:EtrA} for $k\le6$ in rational arithmetic, using the inverse of the $k!\times k!$ Weingarten Gram matrix, and obtained the same values. In other checks we used the Weingarten function of IntegrateUnitary.jl \cite{45}, which is based on the character expansion of $\Wg_D$ given in Section~\ref{sec:setup}. For square channels distributed according to the uniform measure we evaluated \eqref{eq:EtrA} by factorization on central functions. The results agree exactly with the inversion of the Gram matrix for $k\le5$, and with Eqs.~\eqref{eq:EtrA_char} and \eqref{eq:J2} for $6\le k\le10$. Direct enumeration of \eqref{eq:EtrA} for $k=2,4,6,8$ gives the same values. Moreover, expanding $\Tr(A^k)$ in monomials of the entries of a Haar unitary matrix of size $D$, we integrated the monomials separately with the program. For $2\le k\le4$ and $(d_1,d_2,M)=(2,2,2),(2,3,2),(1,3,3)$ we recover the values obtained from \eqref{eq:EtrA} with the Gram matrix. This checks the index contraction used to establish \eqref{eq:EtrA}, rather than the Weingarten formula \eqref{eq:wg}, which is used in both computations (except for $d_1=1$, where the program uses the moments of a random unit vector).

To verify the results of Table~\ref{tab:PQ} independently, let $(d_1,d_2,M)=(p_1m,\,p_2m,\,p_1p_2m^2)$ and introduce $\varepsilon=1/m$. Each term of \eqref{eq:EtrA_char} can be treated as a Laurent series in $\varepsilon$ with rational coefficients. The quantity $g_j(\alpha):=p_2^2\,[\varepsilon^2]\mu_{2j}$ depends only on the ratio $\alpha=p_1/p_2$. By Proposition~\ref{prop:structure} it is a polynomial of degree one in $\alpha^{-2}$. Evaluating $g_j$ exactly along fourteen rays, we determined the coefficients of $\alpha^{e}$, $-6\le e\le2$, from nine of them, and reproduced the remaining five. For $j\le12$ all terms vanish except possibly those of $\alpha^0$ and $\alpha^{-2}$, with coefficients $-P_j$ and $Q_j$. The coefficients of $\varepsilon$ and $\varepsilon^3$ vanish. These checks confirm the coefficients on the support obtained in Proposition~\ref{prop:structure}, but do not by themselves exclude terms outside the range studied. At order $\varepsilon^4$ the procedure gives $t_{20}$ of \eqref{eq:Q}. Table~\ref{tab:square} and the exact values of $\mathbb{E}\tr(X^3)$ and $\mu_2$ used in Section~\ref{sec:classical} were also obtained by rational arithmetic.

The data of Section~\ref{sec:edge}, including Fig.~\ref{fig:spectrum}, were generated from complex Ginibre matrices using Eq.~\eqref{eq:reduction}. The Tracy--Widom density in Fig.~\ref{fig:spectrum}(b) was obtained by numerical differentiation of $F_2$, which was evaluated from the Fredholm determinant \eqref{eq:TW} by the Nystr\"om-type method of Ref.~\cite{Bor10}, with $80$-point Gauss--Legendre quadrature on $(s,\infty)$ truncated to $(s,8)$; the mean and standard deviation of the resulting law reproduce the values $-1.7711$ and $0.9018$. To check the sampling based on Eq.~\eqref{eq:reduction}, we compared the results with those obtained for channels sampled from random Choi matrices \cite{4} with QuantumInformation.jl \cite{44}. For $(d_1,d_2,M)=(3,5,15)$, $(5,3,15)$, $(4,4,16)$, $(3,4,24)$ and $(32,32,1024)$, the estimated moments $\mathbb{E}\tr(X^k)$, $k=2,3,4$, agree with the exact values within statistical errors for both methods. The distributions of $\lambda_{\max}(X)$ obtained from the two data sets agree in two-sample Kolmogorov--Smirnov tests. The data of Section~\ref{sec:classical} were generated directly with QuantumInformation.jl. The scripts, the fixed seeds of the random generators, the run logs and the versions of the Julia environments are archived on Zenodo~\cite{Zenodo}, together with a README that lists the script and the run log behind each result.

\section{Proof of Theorem~\ref{thm:joint}}
\label{app:jointedges}

We show that the gap probability of the Laguerre ensemble on the union of the two edge intervals factorizes in the limit, and then transfer the result to $X$.

\begin{proof}
Write $p=d_1^2d_2$ and let $\mu_\pm=(\sqrt p\pm\sqrt{d_2})^2$, $\sigma_\pm=(\sqrt p\pm\sqrt{d_2})(d_2^{-1/2}\pm p^{-1/2})^{1/3}$ be the soft-edge centres and scales for $\widehat W\widehat W^\dagger$. Its eigenvalues form the Laguerre unitary ensemble with weight $w(x)=x^{p-d_2}e^{-x}$ on $(0,\infty)$. Let $\pi_k$ be the orthonormal polynomials for this weight, with positive leading coefficients, and $\phi_k=\sqrt w\,\pi_k$. The correlation kernel is $K_{d_2}(x,y)=\sum_{k=0}^{d_2-1}\phi_k(x)\phi_k(y)$. For fixed $s,t\in\mathbb R$ set
\[
 I_-=(0,\mu_--\sigma_-s),\quad
 I_+=(\mu_++\sigma_+t,\infty).
\]
The joint probability that the standardized lower and upper edges are at most $s$ and $t$, respectively, is the gap determinant of $K_{d_2}$ on $I_-\cup I_+$. Write $K_{ij}$ for the restriction of the kernel from $L^2(I_j)$ to $L^2(I_i)$ for $i,j\in\{-,+\}$. By the marginal Wishart laws, $\det(\Id-K_{--})\to F_2(s)$ and $\det(\Id-K_{++})\to F_2(t)$. For the lower edge this is Theorem~I.1.1 of Ref.~\cite{36}, as in the proof of Theorem~\ref{thm:lower}. For the upper edge we apply Lemma~\ref{lem:tw} along subsequences on which $d_1$ is constant or tends to infinity; every subsequence has such a further subsequence, and the limit does not depend on $d_1$.

To estimate the off-diagonal blocks, use the three-term recurrence
\begin{gather*}
 x\pi_k=a_{k+1}\pi_{k+1}+b_k\pi_k+a_k\pi_{k-1},\\
 a_k=\sqrt{k(k+p-d_2)},\qquad b_k=2k+p-d_2+1 .
\end{gather*}
Under the change of variable $u=(x-p-d_2)/\sqrt{pd_2}$, both probability measures $\phi_{d_2}(x)^2\dd x$ and $\phi_{d_2-1}(x)^2\dd x$ tend to the arcsine law on $[-2,2]$, with density $1/(\pi\sqrt{4-u^2})$. Indeed their moments are diagonal matrix elements of powers of the shifted and rescaled Jacobi matrix. For indices $k=d_2+O(1)$ we have
\[
 \frac{a_k}{\sqrt{pd_2}}\to 1,\qquad
 \frac{b_k-p-d_2}{\sqrt{pd_2}}\to0.
\]
Each fixed moment involves only finitely many neighbouring indices. Counting the closed walks of the resulting constant tridiagonal matrix gives moments $\binom{2j}{j}$ at order $2j$ and zero at odd orders. These determine the compactly supported arcsine law, and the moment convergence implies weak convergence. The endpoints of $I_\pm$ in the new variable tend to $\pm2$, since $\sigma_\pm/\sqrt{pd_2}=d_2^{-2/3}(1\pm\sqrt{d_2/p})^{4/3}$. As the limiting measure has no atoms at either endpoint, the portmanteau theorem yields
\[
 \int_{I_\pm}\phi_k(x)^2\dd x\to0,
 \qquad k=d_2-1,d_2.
\]

The Christoffel--Darboux formula gives
\[
 K_{d_2}(x,y)=\sqrt{pd_2}\,
 \frac{\phi_{d_2}(x)\phi_{d_2-1}(y)
       -\phi_{d_2-1}(x)\phi_{d_2}(y)}{x-y}.
\]
For $x\in I_-$ and $y\in I_+$, $|x-y|\ge(4-o(1))\sqrt{pd_2}$. Thus $\|K_{-+}\|_{\rm HS}\to0$: the squared Hilbert--Schmidt norm is bounded by a constant times the sum of the two products of the vanishing integrals above. The other block is its adjoint.

The positive contractions $K_{--}$ and $K_{++}$ have gap determinants bounded away from zero for fixed $s,t$, so the inverses of $\Id-K_{\pm\pm}$ are uniformly bounded. The block determinant formula factorizes the joint gap probability,
\begin{multline*}
 \det(\Id-K_{--})\det(\Id-K_{++})\det(\Id-B),\\
 B=(\Id-K_{++})^{-1}K_{+-}(\Id-K_{--})^{-1}K_{-+}.
\end{multline*}
Since $\|B\|_1\le C\|K_{-+}\|_{\rm HS}^2\to0$, we have $\det(\Id-B)\to1$. The joint law of the standardized extreme Wishart eigenvalues thus converges to the product of two $F_2$ laws. As in the proofs of Theorems~\ref{thm:upper} and~\ref{thm:lower}, the pinching estimate for $d_1\le d_2^{1/4}$, and Lemma~\ref{lem:Rop} with Weyl's inequality otherwise, show that the largest and the smallest eigenvalues of $X$ and $Z$ differ by $\oP(d_2^{-2/3})$. The centres and scales in \eqref{eq:twsmall} and \eqref{eq:twmin} coincide with those of the Wishart edges, by \eqref{eq:Zstand} and the identity in the proof of Theorem~\ref{thm:lower}, so the joint convergence transfers to $X$.

To conclude, $\|X\|_{\rm op}=\max(\lambda_{\max}(X),-\lambda_{\min}(X))$. In the regime of \eqref{eq:normjoint}, $c>0$ forces $d_1\to\infty$, so that $(1\pm1/d_1)^{4/3}\to1$, while $d_2^{2/3}/d_1\to\delta$. Denoting by $\xi_\pm^{(d_2)}$ the standardized variables, we have $d_2^{2/3}(\lambda_{\max}(X)-2)=d_2^{2/3}/d_1+(1+1/d_1)^{4/3}\xi_+^{(d_2)}$ and $d_2^{2/3}(-\lambda_{\min}(X)-2)=-d_2^{2/3}/d_1+(1-1/d_1)^{4/3}\xi_-^{(d_2)}$. The joint convergence and the continuous mapping theorem give \eqref{eq:normjoint}, and the independence of $\xi_+$ and $\xi_-$ gives $\mathbb{P}(\xi_+\le t-\delta,\ \xi_-\le t+\delta)=F_2(t-\delta)F_2(t+\delta)$, which is \eqref{eq:Fnorm}.
\end{proof}

\end{document}